\pdfoutput=1
\documentclass[11pt]{article}
\usepackage[T1]{fontenc}
\usepackage[utf8]{inputenc}
\usepackage[letterpaper,margin=1in]{geometry}
\usepackage{mathptmx}
\usepackage[scaled=0.92]{helvet}
\usepackage{amsmath,amssymb}
\usepackage{graphicx}
\usepackage{booktabs}
\usepackage{xcolor}
\usepackage{microtype}
\usepackage[font=small,labelfont=bf,labelsep=period]{caption}
\usepackage{titlesec}
\usepackage{authblk}
\usepackage{fancyhdr}
\usepackage{placeins}
\usepackage[numbers,sort&compress]{natbib}
\usepackage{xurl}
\usepackage[colorlinks=true,allcolors=blue!55!black]{hyperref}

\titleformat*{\section}{\large\bfseries}
\titleformat*{\subsection}{\normalsize\bfseries}
\titleformat*{\subsubsection}{\normalsize\bfseries\itshape}
\titlespacing*{\section}{0pt}{2.2ex plus .6ex minus .2ex}{1ex}
\titlespacing*{\subsection}{0pt}{1.8ex plus .5ex minus .2ex}{.7ex}
\titlespacing*{\subsubsection}{0pt}{1.4ex plus .4ex minus .2ex}{.5ex}

\hypersetup{pdftitle={DASFM: Axis-Aware Spatiotemporal Foundation Modeling for Distributed Acoustic Sensing},pdfauthor={Jintao Li, Weichang Li}}

\title{\vspace{-2.5em}\rule{\textwidth}{1.2pt}\\[0.9em]
\textbf{\LARGE DASFM: Axis-Aware Spatiotemporal Foundation Modeling\\[0.25em] for Distributed Acoustic Sensing}\\[0.5em]
\rule{\textwidth}{0.6pt}\vspace{0.3em}}
\author[1]{Jintao Li}
\author[1,2,*]{Weichang Li}
\affil[1]{State Key Laboratory of Ocean Sensing \& Ocean College, Zhejiang University, Zhoushan 316021, China}
\affil[2]{College of Information Science and Electronic Engineering, Zhejiang University, Hangzhou, China}
\affil[*]{Corresponding author: \href{mailto:weichangli@zju.edu.cn}{weichangli@zju.edu.cn}}
\date{}

\begin{document}
\maketitle
\thispagestyle{plain}

\begin{abstract}
\noindent Distributed acoustic sensing (DAS) enables dense, continuous observations across natural and engineered environments. Deep learning increasingly supports the analysis of these records, yet transferring learned representations across acquisition conditions and analysis tasks remains challenging. A common approach treats DAS records as generic images, overlooking the distinct but coupled physical roles of time and distance. Here we introduce DASFM, an axis-aware spatiotemporal foundation model that learns these relationships separately while allowing them to interact. Physical-coordinate encoding anchors this learning to temporal and spatial sampling intervals, rather than array indices alone. Through masked pretraining on diverse marine and terrestrial records, DASFM learns a shared representation that can be adapted to different prediction objectives. In a controlled active-source experiment on one submarine cable, recorded under five acquisition settings with two instruments, all settings contributed unlabeled records to pretraining, and a detector trained with labels from only one transferred to the others with F1 gains over a conventional detector of up to 31.7 percentage points, including 23.4 points across instruments. It also exceeded a masked autoencoder pretrained on the same records but treating them as generic images on every target. The same pretrained encoder also improves whale-call segmentation, cross-year microseismic classification and signal denoising, with the latter two tasks using data excluded from pretraining. These findings demonstrate that explicitly modeling temporal and spatial relationships in DAS records, together with their interaction, supports transferable representations across both observation conditions and analysis tasks.

\medskip
\noindent\textbf{Keywords:} distributed acoustic sensing, foundation model, self-supervised learning, spatiotemporal representation, cross-domain generalization
\end{abstract}

\section{Introduction}

Distributed acoustic sensing (DAS) converts an optical fiber into a dense array of axial strain (or strain-rate) measurements by interrogating changes in coherent backscattered light \cite{zhan2020das,lindsey2021fiberoptic}. A single cable can provide thousands of sensing locations over kilometers, making propagation trajectories, spatial coherence and weak distributed signals visible within a common time--distance domain. Existing telecommunication and subsea cables can be repurposed as large-scale observatories, with applications ranging from earthquake and ambient-noise observation to marine acoustics, infrastructure monitoring and geothermal reservoirs \cite{fernandezruiz2020das,lindsey2019fiber,bouffaut2022eavesdropping}. The same dense, continuous sampling produces more data than can be inspected manually, making automated analysis essential.

Deep learning offers a practical route to such analysis, and networks have been developed for event recognition, phase picking, localization and noise attenuation \cite{zhu2023phasenetdas,yang2023denoising,vandenende2023jdas,zhang2026dasnet}. Many treat a time--channel window as an image and process it with a convolutional network or vision transformer \cite{dosovitskiy2021vit}, as do recent seismic foundation models \cite{sheng2025sfm}. This choice is effective, but most systems are still developed for one task using data from one deployment. An event detector trained on one cable may not transfer to another when channel spacing, coupling or background noise changes, nor does it extend naturally to trajectory segmentation or waveform recovery.

A representation that can be reused across cables and applications would address a basic imbalance in DAS data: continuous acquisition provides abundant measurements, whereas expert labels remain scarce. Acquisitions also differ in sampling rate, channel spacing, gauge length \cite{dean2017gauge}, cable geometry, coupling, instrument response and ambient noise, so a model that performs well on a closed benchmark may require substantial adaptation elsewhere. Foundation modeling offers a route beyond this task-by-task workflow. By learning first from mostly unlabeled observations acquired under different conditions, a shared encoder could provide a common starting point for multiple downstream analyses.

Achieving this goal requires reconsidering the image-like abstraction itself. The two axes of an ordinary image describe the same type of quantity, but those of a DAS record are not interchangeable: one represents time and the other position along the fiber. Temporal variation describes waveform evolution and frequency content, while spatial variation characterizes aperture, coherence and wavenumber. Their interaction determines propagation direction and apparent velocity along the fiber, $v=f/k$, for frequency $f$ in hertz and along-fiber wavenumber $k$ in cycles per meter, so the same wavefield maps to different array patterns when the sampling rate or channel spacing changes. Even routine resizing changes the slope of a propagating arrival and, unless the sampling metadata are adjusted consistently, its implied apparent velocity. A reusable DAS representation should therefore preserve the identities and physical scales of both axes while allowing information to pass between them.

Recent self-supervised studies have begun to explore foundation representations for DAS. Most follow the masked-reconstruction paradigm established by BERT and masked autoencoders: part of the input is hidden, and the model is pretrained to recover the missing content from its visible context \cite{devlin2019bert,he2022mae}. DASFormer applied this strategy to earthquake monitoring \cite{ding2025dasformer}, while DAS-MAE demonstrated few-shot event classification and transfer to a new field application \cite{duan2026dasmae}. MAEPD further combined multi-source masked pretraining with parameter-efficient adaptation for recognition tasks \cite{gui2025maepd}. Together, these studies show that pretraining can improve selected DAS applications, particularly earthquake monitoring and signal recognition. However, the reuse of one encoder across cables, sampling configurations, and fundamentally different output types remains much less explored. This gap also raises a more basic question: how should a foundation representation encode the distinct physical meanings of time and distance while retaining their joint spatiotemporal structure?

Here we introduce DASFM, an axis-aware spatiotemporal foundation model for distributed acoustic sensing. Our central premise is that a reusable DAS representation should distinguish the physical roles of time and distance while learning the relationships that connect them. To realize this idea, DASFM uses separately parameterized spatial and temporal attention to capture relationships across sensing locations and signal evolution within individual channels. Cross-axis interaction brings these complementary views together, allowing the representation to connect temporal behavior with spatial organization. Physical-coordinate encoding further expresses positional relationships in seconds and meters, so that coordinates refer to the same physical intervals across sampling configurations. We pretrain this encoder through masked reconstruction on diverse marine and terrestrial records, so that learning draws on a broad range of signals without requiring a shared set of event labels.

Evaluating such reuse requires recordings in which the measurement conditions change while the observed phenomena remain comparable. Such comparisons are rarely available, because most DAS datasets come from a single deployment configuration or campaign. We use a marine active-source experiment in Zhoushan, where one submarine cable was recorded with different gauge lengths, channel spacings and instruments using the same type of source. Gauge length and channel spacing can therefore be varied individually, and the instrument change can be tested as a whole. We further test reuse across recording campaigns at the Utah FORGE geothermal site, where a classifier adapted on 2022 records is applied without additional labels to records from a 2019 stimulation of a different well. Whale-call segmentation and signal denoising extend the evaluation to other types of output. With labels from a single acquisition setting, DASFM exceeded a conventional detector on the other settings by up to 31.7 percentage points in F1, including 23.4 points on a second instrument. At FORGE, it reached a cross-year F1 of 92.0\%, compared with 80.4\% for a convolutional baseline. These results show that respecting the distinct yet coupled structure of time and distance allows one encoder, pretrained without labels, to be reused across acquisition conditions and analysis tasks.

\section{Results}
\label{sec:results}

\subsection{Axis-aware spatiotemporal foundation modeling}

\begin{figure}[tbp]
  \centering
  \includegraphics[width=\linewidth]{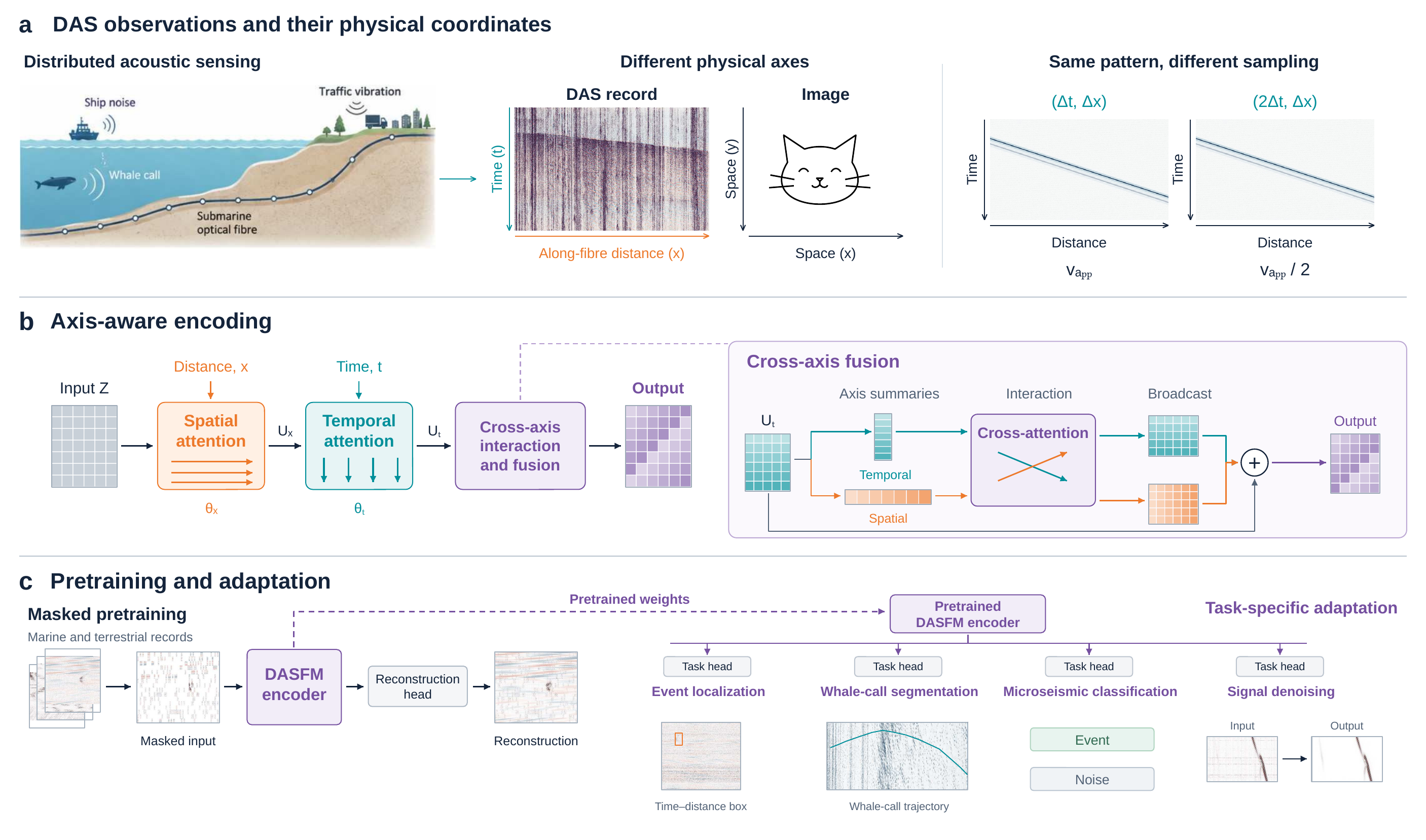}
  \caption{Axis-aware foundation modeling of DAS records. \textbf{a}, A conceptual fiber deployment illustrates representative DAS sensing settings. A measured DAS record has time and along-fiber distance axes, whereas the cat illustration has two spatial axes. The synthetic sampling comparison holds the array pattern fixed. Doubling the temporal sampling interval while retaining the spatial interval halves the apparent propagation speed. \textbf{b}, DASFM applies separate spatial and temporal attention operations; $\theta_x$ and $\theta_t$ denote physical-coordinate rotary encodings in meters and seconds. The resulting grid provides temporal and spatial summaries, which exchange information through cross-attention and are projected and broadcast back to the grid. The right-hand diagram expands the fusion module shown on the left. \textbf{c}, Masked pretraining on marine and terrestrial recordings provides an encoder that can be adapted to event localization, whale-call segmentation, microseismic classification and denoising. The event box and the whale-call curve over the measured DAS background are human annotations.}
  \label{fig:architecture}
\end{figure}

DAS recordings combine temporal evolution at individual sensing locations with relationships across the sensing array. DASFM learns dependencies along each axis separately and connects them through cross-axis interaction, with physical coordinates as the reference for both (Fig.~\ref{fig:architecture}).

Each recording window is divided into rectangular patches, which are projected into feature vectors called tokens. These tokens retain their positions on a time--distance grid, but index offsets alone do not specify the physical separation between observations. DASFM therefore evaluates rotary positional encoding (RoPE) \cite{su2024roformer} using time in seconds and distance in meters, obtained from the sampling rate and channel spacing. For axis $a\in\{t,x\}$, let $c_{a,i}$ denote the physical coordinate of token $i$ and $R_a$ the corresponding rotary transformation. Applying the rotation to query and key vectors gives
\begin{equation}
  \widetilde q_{a,i}^{\top}\widetilde k_{a,j}
  =q_{a,i}^{\top}R_a(c_{a,j}-c_{a,i})k_{a,j}.
  \label{eq:physical_rope}
\end{equation}
The positional contribution to the attention score thus depends on elapsed time or distance, rather than only on the number of intervening tokens. Content-dependent similarity is retained in the query and key vectors, but it is evaluated with a positional transformation determined by the acquisition metadata.

For example, with a fixed spatial patch width, doubling the channel spacing doubles the distance represented by one token step. Index-based encoding assigns the same positional transformation to that step in both acquisitions, whereas physical encoding distinguishes the two separations.

In contrast to processing DAS windows as generic two-dimensional images, DASFM uses separately parameterized attention along space and time. Video transformers also factorize attention over space and time, mainly to make joint attention tractable \cite{bertasius2021timesformer,arnab2021vivit}; here the factorization follows the distinct physical roles of the two axes and is complemented by cross-axis fusion and physical-coordinate encoding. The two updates act sequentially on the same token grid, allowing temporal modeling to incorporate the spatial context gathered by the preceding operation. Let $Z^{(l)}\in\mathbb{R}^{N_t\times N_s\times D}$ denote the input to block $l$, where $N_t$ and $N_s$ are the temporal and spatial token counts and $D$ is the feature dimension. Suppressing normalization, the spatial update is
\begin{equation}
  U_x^{(l)}=Z^{(l)}+\operatorname{Attn}_x\!\left(Z^{(l)};x\right),
  \label{eq:spatial_attention}
\end{equation}
followed by the temporal update
\begin{equation}
  U_t^{(l)}=U_x^{(l)}+\operatorname{Attn}_t\!\left(U_x^{(l)};t\right).
  \label{eq:temporal_attention}
\end{equation}
Spatial attention operates at each temporal position, and temporal attention operates at each spatial position. Both residual updates retain the grid and its correspondence to the recording. Separate parameterization reflects the distinct physical roles of time and distance; it does not assume that the wavefield is separable, as their coupling is learned through the sequential updates and cross-axis fusion.

A propagating signal may appear at different locations with a delay, so relating its responses requires information that spans both time and distance. The sequential axial updates already provide such a route through the grid. DASFM supplements this route with direct interaction between summaries organized along the two axes. A temporal summary aggregates spatial context at each temporal position, whereas a spatial summary aggregates temporal context at each spatial position.

Both summaries are derived from $U_t^{(l)}$. The operator $\mathcal P_t$ averages over space and projects the result to a lower feature dimension while retaining temporal positions; $\mathcal P_x$ averages over time and projects the result while retaining spatial positions. The fused grid is
\begin{equation}
  \widetilde Z^{(l)}=U_t^{(l)}
  +\operatorname{Attn}_{\mathrm{fusion}}\!\left(
  \mathcal P_t(U_t^{(l)}),\,\mathcal P_x(U_t^{(l)})\right).
  \label{eq:axis_fusion}
\end{equation}
Here $\operatorname{Attn}_{\mathrm{fusion}}$ represents bidirectional cross-attention between the summaries together with their residual updates, output projections, broadcasting and gated return to the grid. Temporal summaries query spatial summaries, and spatial summaries query temporal summaries. The returned information supplies each grid position with the updated context associated with its temporal and spatial coordinates.

\subsection{Multi-source pretraining}

The pretraining corpus includes continuous marine observations from the OOI South and North cables, approximately 14,000 Ridgecrest DAS windows, and Zhoushan active-source records from all five acquisition settings. No annotations are used at this stage. Together, these sources include whale calls, seismic waves, controlled-source responses and background noise, with substantial traffic-generated signals also present in the Ridgecrest records. We pretrain DASFM by reconstructing masked portions of these recordings from visible context. The learning target is the observation itself, allowing sources collected for different purposes to contribute to the same representation.

\begin{figure}[tbp]
  \centering
  \includegraphics[width=\linewidth]{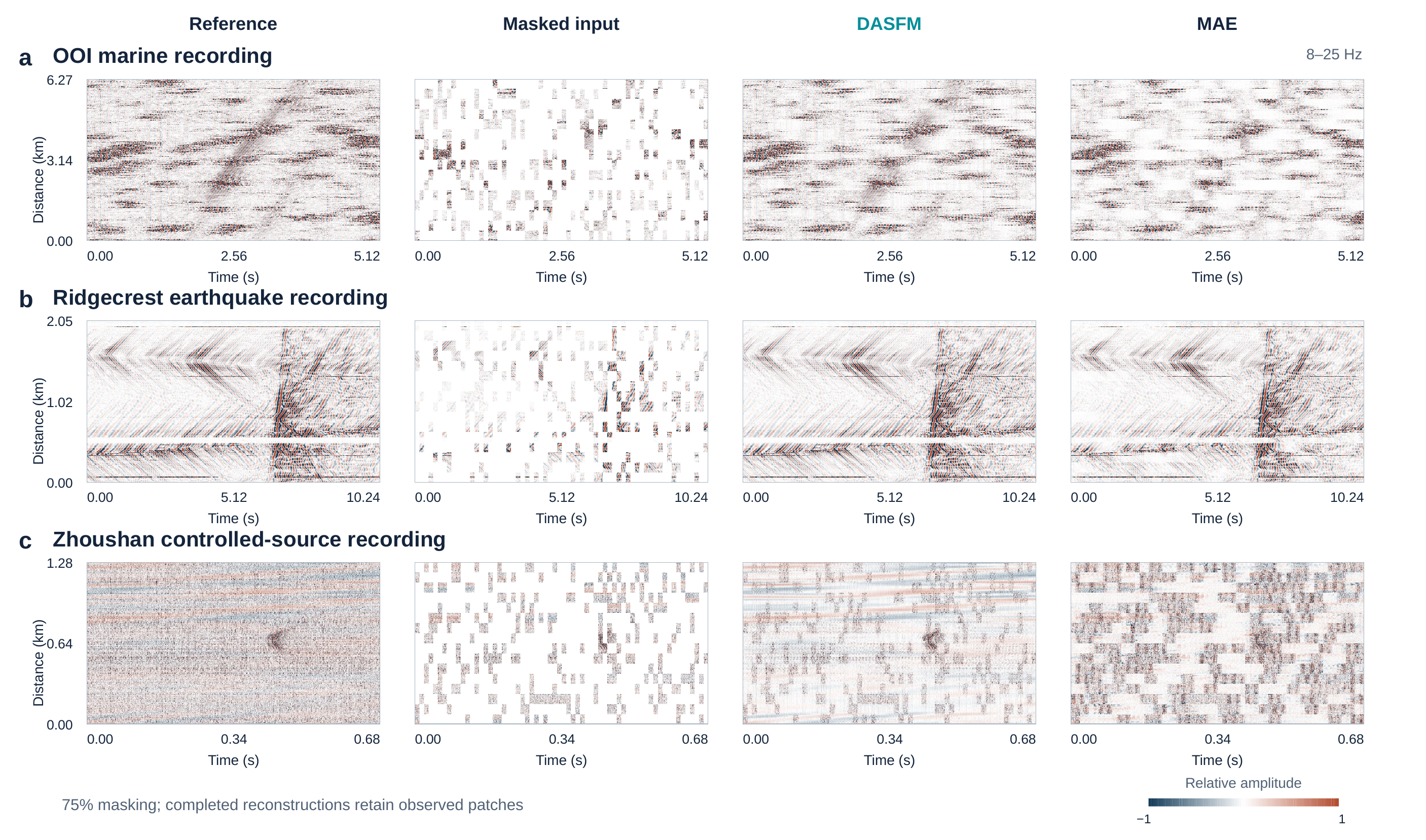}
  \caption{Reference inputs, inputs with 75\% of patches masked, and completed reconstructions are shown for \textbf{a}, an OOI marine recording in the 8--25 Hz input band, \textbf{b}, a Ridgecrest earthquake recording and \textbf{c}, a Zhoushan controlled-source recording. Observed patches retain their input values in the completed reconstructions. Each row uses the same mask and reference-derived amplitude scale for the two models. The examples show reconstruction of records from the pretraining sources. Additional reconstruction examples and residuals are shown in Fig.~\ref{fig:s12}.}
  \label{fig:pretraining}
\end{figure}

Masked reconstruction requires the model to connect visible observations across gaps that interrupt extended arrivals or obscure localized features. Figure~\ref{fig:pretraining} shows this problem in marine, earthquake and controlled-source records. The completed outputs recover recognizable signal structures across masked regions. Residuals are shown in Fig.~\ref{fig:s12}.

DASFM achieved a lower mean normalized mean squared error (NMSE) and a higher mean correlation coefficient than the no-fusion variant, the index-based RoPE variant and a masked autoencoder (MAE) that treats records as generic images (Table~\ref{tab:pretraining_reconstruction}). This improvement shows that the encoder can recover masked signal content more accurately.

\subsection{Event localization and cross-acquisition generalization}

The Zhoushan marine active-source experiment provides a controlled setting well suited to evaluating DASFM's localization performance and generalization. An existing submarine telecommunications cable records signals excited by a vessel-borne electrical sparker over an observation span of more than 30~km. Individual target signals occupy a relatively small portion of these extended time--distance records, allowing detection and delineation to be evaluated against identifiable source events. Acquisitions with different gauge lengths, channel spacings and instruments further allow the same analysis task to test generalization under changed measurement conditions. Because the cable, source type and site are shared, the acquisitions made with the same instrument isolate the effects of gauge length and channel spacing. The acquisition with the second instrument was recorded on the following day, so the instrument and recording day change together and are tested as a whole.

Event localization here concerns the extent of a signal in the time--distance record, represented by an annotated bounding box, rather than the geographical position of its source. We assess detection and localization jointly using F1, which combines precision and recall. F1@30 and F1@50 require an intersection over union (IoU) between the predicted and annotated boxes of at least 0.3 and 0.5, respectively. The latter therefore places a stricter requirement on agreement with the annotated signal extent and is the primary metric for the comparisons below. Both thresholds are reported in Table~\ref{tab:main_results}, with complete results in Supplementary Section~\ref{supp:zhoushan}.

With the complete labeled training set, pooled across all five acquisitions, DASFM outperformed Faster R-CNN \cite{ren2015faster}, the randomly initialized DASFM architecture (Scratch), and a masked autoencoder (MAE) pretrained on the same corpus with the same procedure but treating records as generic images. Under the stricter F1@50 criterion, DASFM exceeded Faster R-CNN by 2.68 percentage points (Table~\ref{tab:main_results}). This indicates an advantage in matching the annotated signal extent even with full supervision, while the comparison with Scratch also shows the benefit of pretraining for the same architecture. With 10\% of the labels and a frozen encoder, DASFM exceeded MAE by 11.1 points in F1@50 (77.76\% vs 66.69\%), indicating that useful localization features are available before backbone adaptation (Table~\ref{tab:zhoushan_low_labels}).

\begin{figure}[tbp]
  \centering
  \includegraphics[width=\linewidth]{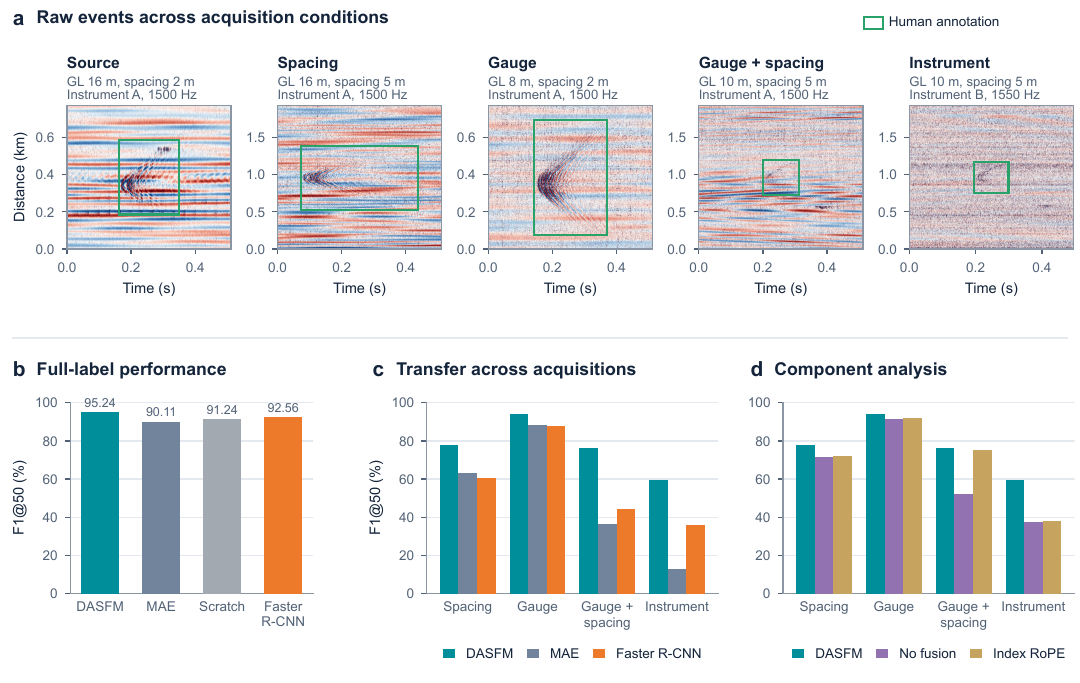}
  \caption{Event localization under controlled changes in acquisition settings on one submarine cable. \textbf{a}, Unfiltered raw events from the five Zhoushan acquisition conditions, with human-annotated time--distance boxes in green. Labels describe changes relative to the training condition (Source; instrument A, 1500 Hz, 16 m gauge length (GL), 2 m channel spacing): Spacing and Gauge change channel spacing or gauge length, Gauge + spacing changes both, and Instrument uses instrument B at 1550 Hz with changed gauge length and spacing. Each crop contains 768 time samples and 384 channels, so physical extents vary with sampling rate and channel spacing. The examples show distinct events with local coordinates and independently scaled amplitudes. \textbf{b}, Full-label performance. \textbf{c}, Generalization from Source to the four target conditions. \textbf{d}, Corresponding comparisons with cross-axis fusion removed or physical coordinates replaced by index-based RoPE. F1@50 matches predicted and reference time--distance boxes at an IoU threshold of 0.50. Results are reported separately for each target condition.}
  \label{fig:zhoushan}
\end{figure}

Observing systems accumulate continuous records under many acquisition settings, whereas expert labels may exist for only a few. We therefore asked whether labels from one setting can extend an analysis to the others. Unlabeled records from all five settings were included in pretraining, but the detector was trained using labels from a single acquisition condition and applied directly to the other acquisitions without retraining on the target data. We selected the acquisition with the largest sample set as the source domain (Source) to provide sufficient supervised training data. This acquisition used a 16~m gauge length and 2~m channel spacing. Three targets from the same instrument changed channel spacing (Spacing), gauge length (Gauge), or both (Gauge + spacing). A fourth (Instrument) used another instrument together with changes in gauge length, spacing and sampling rate. Gauge length is the measurement interval along the fiber, whereas channel spacing is the separation between output channels. The targets therefore probe different changes in observation, rather than simply different array sizes (Fig.~\ref{fig:zhoushan} and Supplementary Section~\ref{supp:zhoushan}).

DASFM outperformed MAE and Faster R-CNN on all four targets, and its advantage over Faster R-CNN was substantially greater than in the full-data comparison. When gauge length and channel spacing changed together, the gain reached 31.67 percentage points. The Instrument target is the most demanding. It shares its gauge length and channel spacing with Gauge + spacing and differs only slightly in sampling rate (1550 vs 1500~Hz), yet every model scored lower on it. Because the instrument and recording day change together, instrument response, background noise and sea conditions may all contribute to this difficulty. DASFM nonetheless exceeded Faster R-CNN by 23.44 percentage points on this target. MAE was pretrained on the same records, yet DASFM exceeded it by 5.44 to 46.63 points across the four targets, so exposure to the target settings during pretraining does not by itself account for the advantage. Unlabeled records can thus help extend an analysis beyond the setting in which labels were collected, provided that the representation suits the measurement.

The component comparisons further indicate which parts of the design support this transfer. Removing cross-axis fusion reduced F1@50 by 24.09 percentage points on the Gauge + spacing target and by 22.08 points on the Instrument target. Thus, although attention is learned separately along the two axes, exchanging information between them is important for maintaining performance in these settings. Replacing physical positional encoding with index-based RoPE produced a different pattern. Its largest reduction, 21.21 percentage points, occurred on the Instrument target, whereas the differences on the same-instrument targets were smaller. The benefit of physical coordinates was therefore most pronounced on the Instrument target. From Gauge + spacing to Instrument, F1@50 fell by 16.80 points for DASFM and 36.93 points for the index-based variant. F1@30 fell by 2.24 and 17.12 points, respectively, so the additional loss was not confined to box precision. The two targets have nearly identical sampling coordinates (1500 and 1550~Hz, with the same channel spacing), which suggests that physical coordinates support features more robust to this combined change, rather than acting through coordinate alignment alone. The effect of fusion under combined changes was not confined to box precision. When only channel spacing or gauge length changed, F1@30 with and without fusion differed by less than 3 points. When several settings changed together, removing fusion reduced F1@30 by 26.12 points on Gauge + spacing and 28.55 points on Instrument (Supplementary Section~\ref{supp:zhoushan}). Cross-axis interaction therefore also supports event detection itself under combined acquisition changes.

\subsection{Reuse across distinct DAS analyses}

DAS observations are also used for analyses that require different information from a record. We therefore adapted the same pretrained encoder to whale-call delineation, microseismic classification and denoising.

\subsubsection{Continuous whale-call trajectory segmentation}

A whale call recorded across many sensing locations forms an acoustic arrival trajectory in the time--distance domain. Extracting this trajectory reveals when and where the call is recorded along the cable, extending event recognition to the delineation of its distributed acoustic structure. Continuous observations from the OOI North submarine cable, on which low-frequency whale calls have been documented \cite{wilcock2023whale}, provide a setting for examining this capability.

Comparison with manually traced annotations showed that DASFM recovered a larger fraction of points along the annotated whale-call trajectories. Its trajectory-point recall reached 86.42\%, exceeding U-Net \cite{ronneberger2015unet} by 6.29 percentage points and also outperforming MAE (Table~\ref{tab:main_results}). Higher tolerant pixel F1 further indicated closer agreement with the annotated time--distance structure. Together, these results show improved coverage and delineation of whale-call trajectories within continuous observations (Fig.~\ref{fig:whale}). Evaluation details and additional metrics are provided in Supplementary Section~\ref{supp:whale}.

\begin{figure}[tbp]
  \centering
  \includegraphics[width=\linewidth]{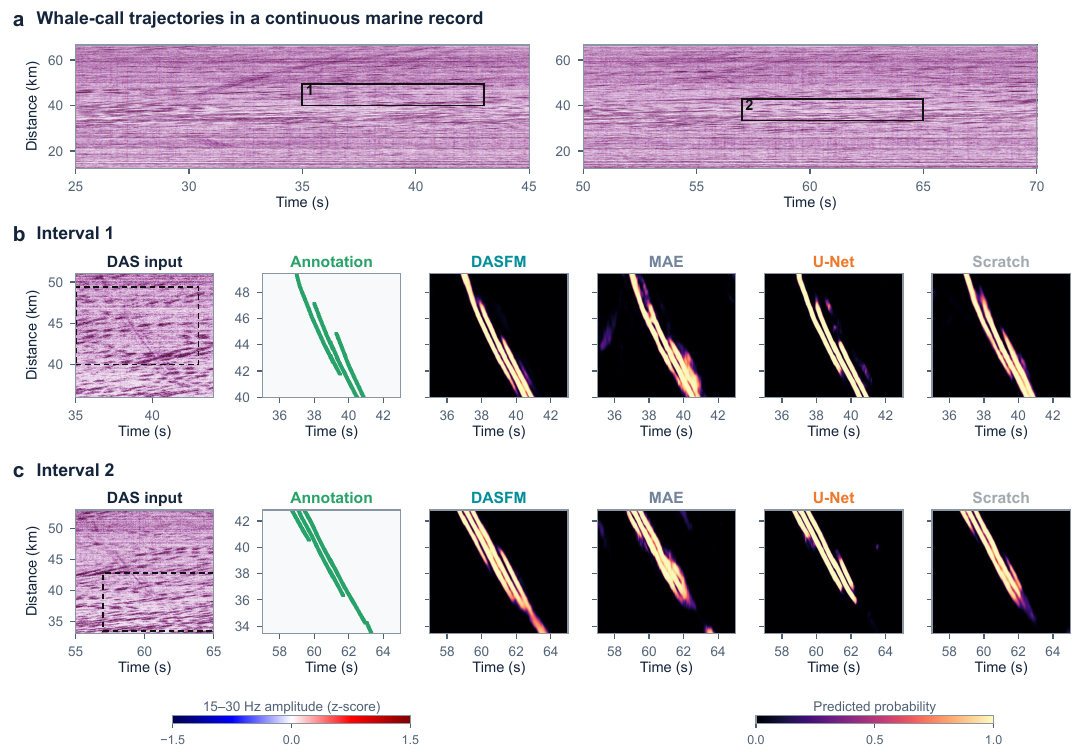}
  \caption{Whale-call trajectory segmentation in continuous marine records. \textbf{a}, Two 20-second intervals (25--45 s and 50--70 s) from an OOI North recording, showing whale-call trajectories and the regions enlarged below. \textbf{b,c}, Local DAS observations at 35--43 s and 57--65 s, respectively, with raster annotations and predicted probabilities from DASFM, MAE, U-Net and the randomly initialized encoder. The DAS input panels show a wider window; the dashed box marks the region shown in the other panels. For display, the 15--30 Hz signals are standardized channel by channel using the mean and standard deviation over the full recording. Overview and DAS input panels share the same blue-white-red limits of $[-1.5,1.5]$ standard deviations. All probability maps use the same color scale. Full-length predictions from all five evaluated models, including DeepLabV3 \cite{chen2017deeplabv3}, appear in Fig.~\ref{fig:s7}.}
  \label{fig:whale}
\end{figure}

\subsubsection{Microseismic event classification for geothermal monitoring}

Developing enhanced geothermal systems requires understanding how subsurface reservoirs respond to stimulation and fluid circulation. Microseismic activity can track the response of a geothermal reservoir to changes in fluid pressure and plant operation \cite{li2018brady}. Distinguishing events from background noise is therefore a foundational step for subsequent event location and reservoir analysis. We used DAS recordings from Utah FORGE (Frontier Observatory for Research in Geothermal Energy), a field laboratory for enhanced geothermal research \cite{utahforgeproject}, to evaluate DASFM's ability to identify microseismic events. Records from two stimulation campaigns provide a test that monitoring practice requires but few labeled datasets allow: a classifier adapted on one campaign must screen events in another. The 2019 records were acquired during stimulation of a different injection well from the 2022 records, so source locations and source--fiber geometry differ \cite{lellouch2021forge}. We adapted each model on the 2022 data and applied it directly to the 2019 records, with decision thresholds fixed on the 2022 validation set and no 2019 data used for adaptation. None of the FORGE classification records entered pretraining, so this evaluation also tests the encoder on data independent of its pretraining corpus.

Under the same 10-epoch adaptation budget, performance on the 2022 test set saturated quickly for the strongest models, with F1 of 98.65\% for DASFM and 97.78\% for ResNet-50 \cite{he2016resnet}, while pretraining gave DASFM a clear advantage over random initialization (Table~\ref{tab:main_results}). The cross-year evaluation therefore provides the discriminating comparison.

Applied directly to the 2019 records, which contain 156 events, the model adapted on 2022 data achieved an F1 of 92.04\%, exceeding ResNet-50 by 11.62 percentage points (Table~\ref{tab:main_results}). MAE and Scratch reached only 34.87\% and 37.67\%, although MAE was pretrained on the same corpus with the same procedure as DASFM. Thus, models with similar performance on the 2022 test set differed substantially in their ability to recognize events in another recording period. DASFM's stronger cross-year performance indicates that its event--noise distinction depends less on characteristics specific to the adaptation data.

\subsubsection{Seismic signal denoising}

Denoising extends the use of the encoder from predicting labels and regions to recovering signal amplitudes. It is closely related to masked pretraining, but requires separating signals from noise rather than filling missing observations. To generate clean signals, we randomly cropped regions from the Marmousi2 velocity model \cite{martin2006marmousi2}, varied fiber and source positions, and simulated seismic propagation using Deepwave \cite{richardsondeepwave}. We then combined the simulated signals with recorded FORGE noise, providing known targets against which both strong and weak signal recovery could be assessed.

We assessed recovery using the signal-to-noise ratio (SNR) gain from noisy input to denoised output. DASFM achieved a mean gain of 13.776~dB, outperforming the randomly initialized model, MAE and U-Net (Table~\ref{tab:main_results}). This improvement indicates closer recovery of the target signal amplitudes. Because strong arrivals contribute heavily to the original-amplitude evaluation, we also used automatic gain control (AGC) to reduce amplitude contrasts and give weaker signal regions greater weight.

\begin{figure}[tbp]
  \centering
  \includegraphics[width=\linewidth]{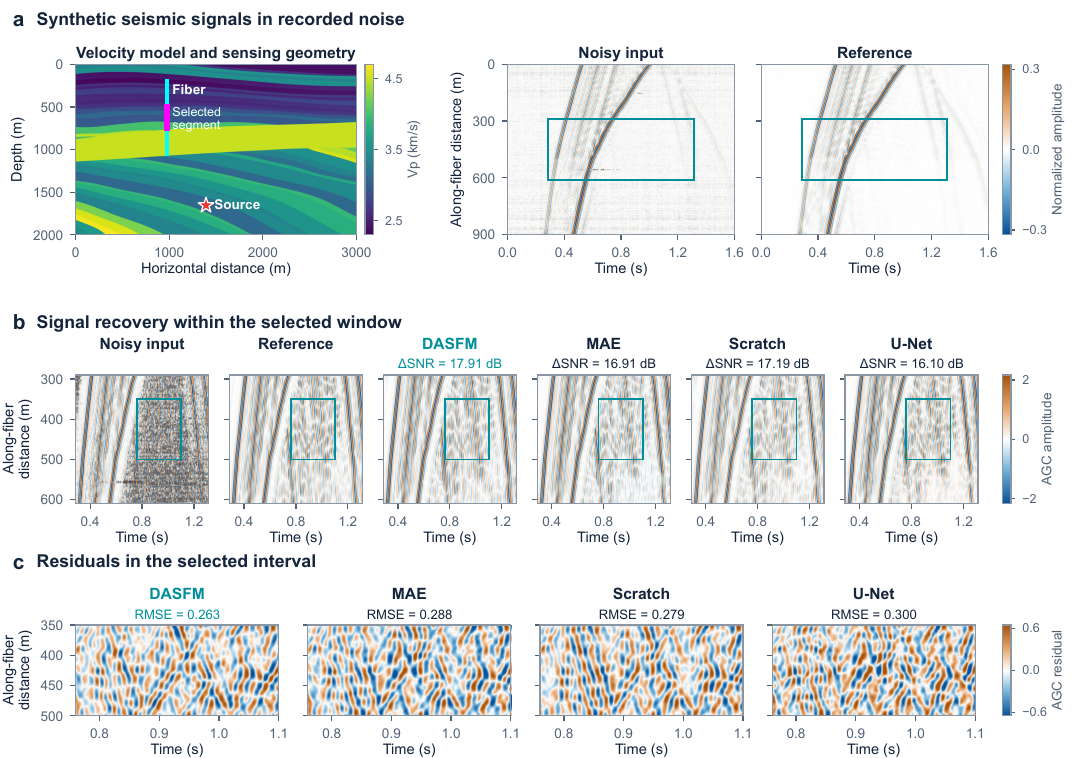}
  \caption{Seismic signal recovery in recorded noise. \textbf{a}, Regional Marmousi2 P-wave velocity model with the synthetic source and vertical sensing fiber, alongside the complete noisy record and clean reference. The highlighted fiber segment and boxes identify the window in b. \textbf{b}, Noisy input, reference and four model outputs within that window after automatic gain control (AGC). Labels report the AGC-domain SNR gain ($\Delta\mathrm{SNR}$) over the noisy input for the displayed window; larger gains indicate better recovery. \textbf{c}, Prediction-minus-reference residuals after the same AGC, enlarged from the boxed interval in b. Labels report the root mean squared error (RMSE) within this enlarged interval; smaller errors indicate closer agreement with the reference. The four models share one symmetric residual scale. Metrics are calculated before display clipping. All time and along-fiber distance axes refer to the complete record, with along-fiber distance increasing downward from the shallow end of the fiber. The outputs share the reference-derived gain and symmetric display limits. Amplitude and residual comparisons and paired input-size comparisons appear in Figs.~\ref{fig:s8} and~\ref{fig:s9}.}
  \label{fig:denoising}
\end{figure}

DASFM retained its advantage after AGC, showing that the improvement was not confined to the high-amplitude portions that dominate the raw-domain score (Supplementary Section~\ref{supp:denoising}). In the Marmousi2 example, all four models recover the main arrival structures (Fig.~\ref{fig:denoising}). Residuals and AGC scores reveal amplitude differences that are not apparent in the outputs.

The recovery benefit also persisted when DASFM was applied directly to complete records larger than the windows used for downstream training. Both raw-amplitude and AGC SNR gains remained higher than with random initialization (Supplementary Section~\ref{supp:denoising}). Predictions for the same physical region under window-sized and complete-record inputs retained the main recovered structures (Fig.~\ref{fig:s9}). This ability allows a wider time--distance context to be processed in a single prediction, without assembling separately denoised patches.

\begin{table}[tbp]
\caption{Performance across four downstream DAS analyses. F1 scores and recall are percentages; SNR gains are in dB. Higher values are better for every metric. Parentheses beside the best value give its margin over the second-best result, in percentage points for F1 and recall and in dB for SNR gain. Scratch denotes DASFM without pretraining. Cross-acquisition generalization and component comparisons are shown in Fig.~\ref{fig:zhoushan}.}
\label{tab:main_results}
\centering\small
\begin{tabular*}{\linewidth}{@{\extracolsep{\fill}}lrrrr@{}}
\toprule
\multicolumn{5}{@{}l}{\textbf{Zhoushan event localization, full-data training}} \\
\addlinespace[2pt]
Metric & DASFM & MAE & Scratch & Faster R-CNN \\
\midrule
F1@30 & \textbf{97.51}\,\textcolor{black!60}{\scriptsize (+0.26)} & 95.24 & 96.31 & 97.25 \\
F1@50 & \textbf{95.24}\,\textcolor{black!60}{\scriptsize (+2.68)} & 90.11 & 91.24 & 92.56 \\
\bottomrule
\end{tabular*}
\par\vspace{6pt}
\begin{tabular*}{\linewidth}{@{\extracolsep{\fill}}lrrrrr@{}}
\toprule
\multicolumn{6}{@{}l}{\textbf{Whale-call trajectory segmentation}} \\
\addlinespace[2pt]
Metric & DASFM & MAE & Scratch & U-Net & DeepLabV3 \\
\midrule
Trajectory-point recall & \textbf{86.42}\,\textcolor{black!60}{\scriptsize (+6.29)} & 76.08 & 76.52 & 80.13 & 60.69 \\
Tolerant pixel F1 & \textbf{79.41}\,\textcolor{black!60}{\scriptsize (+2.64)} & 74.67 & 73.38 & 76.77 & 70.40 \\
\bottomrule
\end{tabular*}
\par\vspace{6pt}
\begin{tabular*}{\linewidth}{@{\extracolsep{\fill}}lrrrr@{}}
\toprule
\multicolumn{5}{@{}l}{\textbf{Microseismic event classification}} \\
\addlinespace[2pt]
Metric & DASFM & MAE & Scratch & ResNet-50 \\
\midrule
2022 F1 & \textbf{98.65}\,\textcolor{black!60}{\scriptsize (+0.87)} & 87.56 & 76.33 & 97.78 \\
2019 F1 & \textbf{92.04}\,\textcolor{black!60}{\scriptsize (+11.62)} & 34.87 & 37.67 & 80.42 \\
\bottomrule
\end{tabular*}
\par\vspace{6pt}
\begin{tabular*}{\linewidth}{@{\extracolsep{\fill}}lrrrr@{}}
\toprule
\multicolumn{5}{@{}l}{\textbf{Seismic signal denoising}} \\
\addlinespace[2pt]
Metric & DASFM & MAE & Scratch & U-Net \\
\midrule
Raw $\Delta$SNR & \textbf{13.776}\,\textcolor{black!60}{\scriptsize (+0.635)} & 12.922 & 13.141 & 9.895 \\
AGC $\Delta$SNR & \textbf{21.577}\,\textcolor{black!60}{\scriptsize (+0.451)} & 21.024 & 21.126 & 20.197 \\
\bottomrule
\end{tabular*}
\end{table}

\section{Discussion}
\label{sec:discussion}

DAS records can be stored as images, but the relationships to be learned along their axes are physically different. DASFM represents this distinction through separate spatial and temporal attention, then connects the two through cross-axis interaction. Physical coordinates give the resulting relationships an explicit time and distance reference. The experiments test whether a representation built in this way, and learned without labels, remains usable when the conditions of measurement change.

The two field experiments provide complementary evidence. Zhoushan offers experimental control. Cable, site and source type are shared while gauge length and channel spacing change individually or together, and a second instrument used on the following day provides a harder test. Unlabeled records from every setting are available for pretraining. This matches a common situation in DAS monitoring, where recordings are abundant but annotations cover few acquisition conditions. Labels from one setting supported localization in the others, and the component comparisons link this transfer to the design: cross-axis fusion sustains both detection and delineation when several settings vary together, and physical coordinates help most when the instrument and recording day also change. FORGE offers independent data. None of its classification records entered pretraining, and the classifier was adapted on one stimulation campaign and applied to another from a different well. Cross-year F1 rose from 80.42\% for ResNet-50 to 92.04\% for DASFM, showing that the benefit is not limited to recordings represented in the pretraining corpus. Together, the experiments support reuse both across measurement settings within a deployment and across campaigns outside the pretraining data.

The other tasks extend the argument beyond robustness of one predictor. Whale-call segmentation requires a continuous spatial output, classification requires a decision for an entire window, and denoising requires amplitude recovery. Improvements across these outputs show that the learned features can support objectives beyond reconstruction itself.

DASFM requires computation comparable to the MAE baseline at the training input size (70.4 vs 68.8 GFLOPs per encoder block), and axis-wise attention scales more slowly as records lengthen (Supplementary Section~\ref{supp:compute}), which favors its use in continuous processing systems such as FiLark \cite{li2026filark}.

Physical coordinates currently encode sampling rate and channel spacing; extending them to gauge-length averaging, cable geometry and directional sensitivity \cite{nasholm2022array} is a natural next step. Resampling to a channel spacing of half the gauge length could standardize their ratio, but cannot undo averaging or restore attenuated information. Likewise, distance along a curved fiber does not fully describe the physical arrangement of its sensing locations. These effects, together with coupling and instrument response, may still require adaptation. Further evaluation across cable layouts and measurement systems will clarify the conditions under which the representation can be reused, and field validation of denoising will examine the signal properties needed by the intended analysis.

Overall, DASFM provides a common starting point for analyses that ask different questions of DAS recordings. Treating time and distance as separate axes coupled through cross-axis interaction improves both cross-acquisition localization and the adaptation of learned features to segmentation, classification and signal recovery. Its advantage over a masked autoencoder pretrained on the same records suggests that the way time and distance are represented contributes to this reuse. As fiber-optic observations accumulate for different purposes, such a representation suggests how they could support one another, so that scarce labels reach further. More broadly, designing a model around the physical meaning of its measurement axes may also benefit foundation models for other scientific data.

\section{Materials and Methods}
\label{sec:methods}

\subsection{Data representation}

Pretraining combines marine and terrestrial DAS observations, while downstream evaluation uses Zhoushan active-source records, OOI whale-call recordings, FORGE event/noise examples and synthetic seismic signals mixed with recorded FORGE noise. Pretraining uses no annotations. Zhoushan and OOI records contribute to both pretraining and downstream evaluation, whereas the FORGE classification and denoising data are excluded from pretraining. Each input $X\in\mathbb R^{C\times T\times S}$ contains four aligned signal views, where $T$ and $S$ count temporal samples and sensing channels. The views combine a base signal with three band-filtered versions, or repeat a selected band across the four input channels. Frequency bands are chosen according to the acquisition bandwidth. This representation exposes different spectral portions of a recording while preserving their common time--distance coordinates. The views are normalized using a robust amplitude scale before patch projection.

Non-overlapping rectangular patches of size $P_t\times P_s$ are projected to feature tokens. For zero-based patch indices, their physical coordinates are
\begin{equation}
 t_i=iP_t/f_s,\qquad x_j=jP_s\Delta x,
 \label{eq:physical_coordinates}
\end{equation}
where $f_s$ is sampling rate and $\Delta x$ is channel spacing. These coordinates enter the axis-specific rotary transformations described in Section~\ref{sec:results}, allowing positional relationships to reflect elapsed time and along-fiber distance rather than index offsets alone. Acquisition-specific preparation and encoder dimensions are given in Supplementary Sections~\ref{supp:pretraining} and~\ref{supp:architecture}.

\subsection{Pretraining and task adaptation}

During pretraining, 75\% of patches are masked using a mixture of random and structured axis masking. A learned mask token replaces each selected patch embedding, and the complete time--distance grid passes through the encoder. A linear reconstruction head predicts the signal values in all four views. Only masked patches contribute to the training objective,
\begin{equation}
 \mathcal L_{\mathrm{pre}}=\frac{1}{|\mathcal M|}\sum_{p\in\mathcal M}\operatorname{MSE}(\widehat X_p,X_p),
 \label{eq:pretrain_loss}
\end{equation}
where $\mathcal M$ is the masked set and MSE averages over the signal values within a patch. The model therefore learns to recover missing observations from temporal and spatial context without requiring event labels.

For downstream adaptation, the reconstruction head is replaced by a predictor suited to the required output. Event localization uses a dense detection head that predicts an event heatmap, box offsets and localization quality, identifying signal extents in the time--distance record. Whale-call segmentation uses a progressive decoder to recover a dense foreground-probability map from the encoded features. Classification instead pools the representation to predict whether an input window contains an event. A waveform decoder maps the features back to signal amplitudes for denoising.

Denoising adaptation combines an original-amplitude objective with a shared-AGC objective,
\begin{equation}
 \mathcal L_{\mathrm{den}}=
 \operatorname{MSE}(\widehat y,y)
 +\lambda\operatorname{MSE}(G_y\widehat y,G_y y),
 \label{eq:denoising_loss}
\end{equation}
where $y$ is the clean reference, $\widehat y$ is the prediction and $\lambda$ weights the auxiliary term. The stabilized gain $G_y$ is derived from the local RMS of the reference and held fixed during gradient computation. Applying the same gain to both signals gives weak-amplitude regions greater weight while retaining their amplitude discrepancies. The network output remains in the original amplitude domain.

Encoder-based comparisons use the same predictor design within each task. Scratch retains the DASFM architecture but starts from random initialization, whereas a masked autoencoder (MAE) that treats DAS records as generic images, following He et al.~\cite{he2022mae}, provides the pretraining baseline; MAE and the DASFM variants below are pretrained on the same corpus with the same procedure as DASFM. The no-fusion and index-based RoPE variants assess cross-axis interaction and physical-coordinate encoding. In the low-label localization comparison, head-only adaptation freezes the encoder, while Last2 updates its final two blocks and the predictor. Implementation details are given in Supplementary Section~\ref{supp:architecture}.

\subsection{Evaluation}

Zhoushan localization is evaluated both with the complete labeled training set, pooled across all five acquisitions with a held-out split, and by transferring a detector trained on a single acquisition. The Source acquisition provides 953 training and 167 validation samples; all samples from each other group are used to assess transfer without target-specific retraining. F1 at box IoU thresholds of 0.30 and 0.50 measures detection with permissive and stricter overlap requirements, respectively.

Whale-call predictions from overlapping windows are merged before evaluation. Trajectory-point recall measures the fraction of annotated center-line points with predicted foreground within $\pm0.08$~s and $\pm3$ channels; tolerant pixel F1 assesses agreement with the annotated support. Classification uses F1 on the 2022 test data and the separate 2019 records, retaining decision thresholds selected on the 2022 validation set.

All denoising models are evaluated on the same 75 realizations against known clean targets. SNR gain is measured from noisy input to prediction, both in the original amplitude domain and after shared reference-derived AGC. Window-sized and complete-record inference additionally test recovery over different input extents, with predictions compared within the same physical region. Task-specific evaluation details are provided in Supplementary Sections~\ref{supp:zhoushan}--\ref{supp:denoising}; single-block inference-resource measurements are described in Supplementary Section~\ref{supp:compute}.

\section*{Data, Materials, and Software Availability}
Code, pretrained model weights and the Zhoushan localization data will be deposited in a public repository (GitHub/Zenodo) upon publication. OOI DAS records \cite{ooidassource}, Ridgecrest DAS records \cite{atterholt2022wavefield} and Utah FORGE data \cite{utahforgeproject} are publicly available from their original sources.

\section*{Author contributions}
J.L. and W.L. designed research; J.L. performed research, developed software and analyzed data; W.L. supervised the work; J.L. wrote the paper with input from W.L.

\section*{Competing interests}
The authors declare no competing interests.

\bibliographystyle{unsrtnat}
\bibliography{references}

\clearpage
\begin{center}
{\Large\bfseries Supplementary Information}
\end{center}
\setcounter{table}{0}\setcounter{figure}{0}\setcounter{equation}{0}
\renewcommand{\thetable}{S\arabic{table}}
\renewcommand{\thefigure}{S\arabic{figure}}
\renewcommand{\theequation}{S\arabic{equation}}
\renewcommand{\theHtable}{supp.\arabic{table}}
\renewcommand{\theHfigure}{supp.\arabic{figure}}
\renewcommand{\theHequation}{supp.\arabic{equation}}

\section*{S1. Data and masked pretraining}
\phantomsection\makeatletter\def\@currentlabel{S1}\label{supp:pretraining}\makeatother

The pretraining corpus includes continuous marine observations from the OOI South and North cables \cite{ooidassource}, approximately 14,000 Ridgecrest DAS windows \cite{atterholt2022wavefield}, and Zhoushan active-source records, including all five acquisition conditions. These observations contain whale calls, seismic waves, controlled-source responses and background noise. Pretraining uses the records only, without any annotations; the FORGE classification data and the denoising data are not part of the corpus. The Ridgecrest windows are not restricted to earthquake signals and include substantial traffic-generated signals.

Training windows retain the sampling rate and channel spacing used to define their physical coordinates. Windows are divided into patches, and the model predicts masked content from visible context. Only masked positions contribute to the reconstruction loss.

The masking ratio is 75\%. Mask patterns are sampled from random patch masking and structured axis masking with probabilities of 0.9 and 0.1, respectively. The structured pattern includes a temporal row and a spatial column, with additional masked patches filling the prescribed ratio.

Composite reconstructions retain observations at visible positions and fill masked positions with predictions. The residual maps show prediction minus reference only within the masked regions, making amplitude errors in the reconstructed content visible.

Table~\ref{tab:pretraining_reconstruction} reports mean normalized mean squared error (NMSE) and mean correlation coefficient for the complete DASFM model, its no-fusion and index-based RoPE variants, and MAE. Lower NMSE and higher correlation indicate closer agreement between reconstructed and target records.

\begin{table}[!htbp]
\caption{Masked-reconstruction performance. No fusion removes cross-axis interaction, Index RoPE replaces physical-coordinate encoding with index-based encoding, and MAE is a masked autoencoder pretrained on the same records but treating them as generic images. NMSE is normalized mean squared error. DASFM achieves the lowest reconstruction error and highest correlation.}
\label{tab:pretraining_reconstruction}
\centering\small
\begin{tabular}{lrr}
\toprule
Model & Mean NMSE $\downarrow$ & Mean correlation $\uparrow$ \\
\midrule
DASFM & \textbf{0.3083} & \textbf{0.8225} \\
No fusion & 0.4055 & 0.6742 \\
Index RoPE & 0.3314 & 0.8081 \\
MAE & 0.8337 & 0.6207 \\
\bottomrule
\end{tabular}
\end{table}

\begin{figure}[!htbp]
  \centering
  \includegraphics[width=\linewidth]{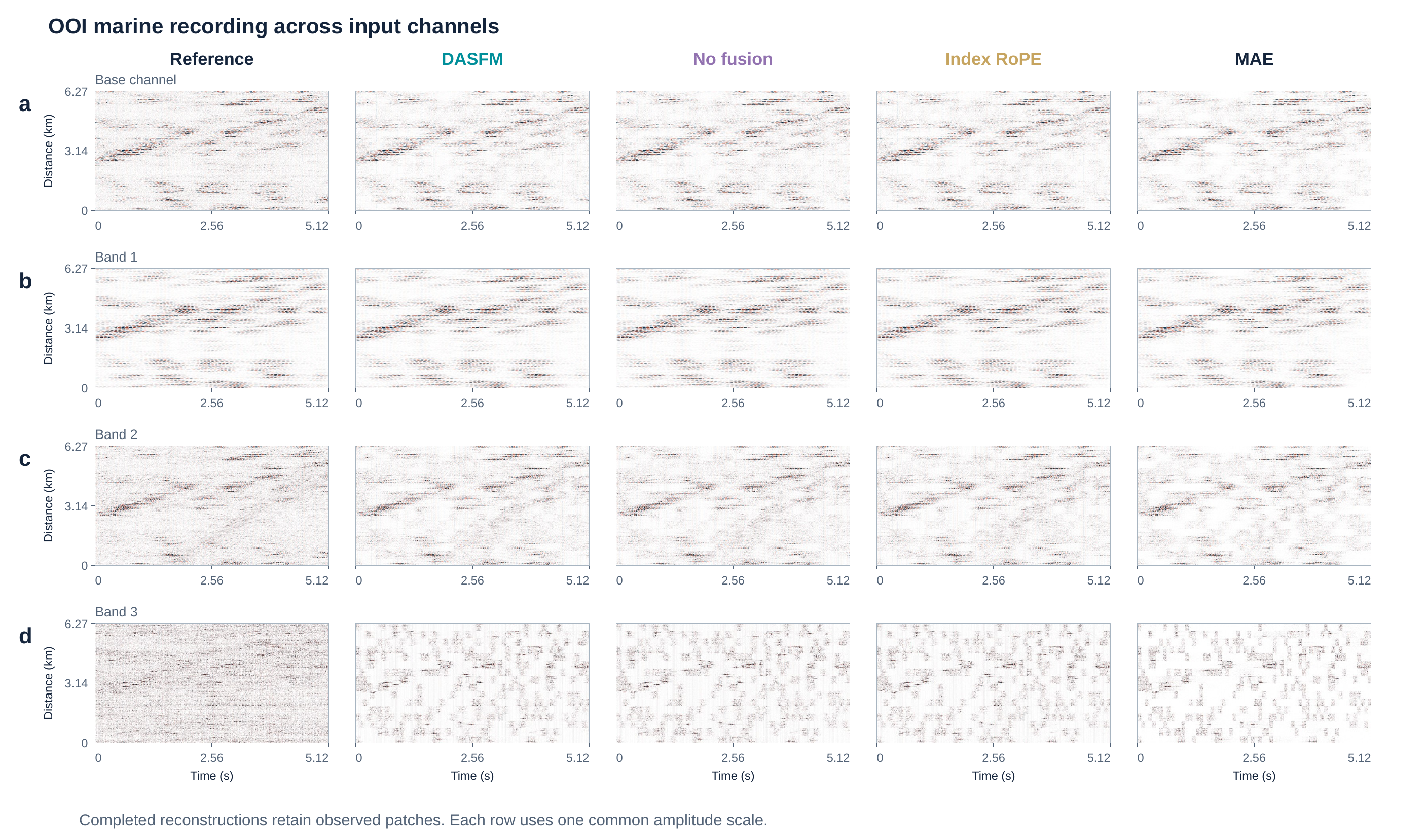}
  \caption{Reconstruction of an OOI marine recording across four input views. Rows \textbf{a--d} show the normalized base view and three frequency-band views (Band 1--3) of the same recording. Columns show the reference, DASFM, the no-fusion variant, Index RoPE and MAE. Completed reconstructions combine observed values at visible patches with predictions at masked patches, so differences should be assessed in the reconstructed regions. Within each row, models share the amplitude limits derived from that row's reference. The panels illustrate reconstruction on pretraining sources.}
  \label{fig:s1}
\end{figure}

\begin{figure}[!htbp]
  \centering
  \includegraphics[width=\linewidth]{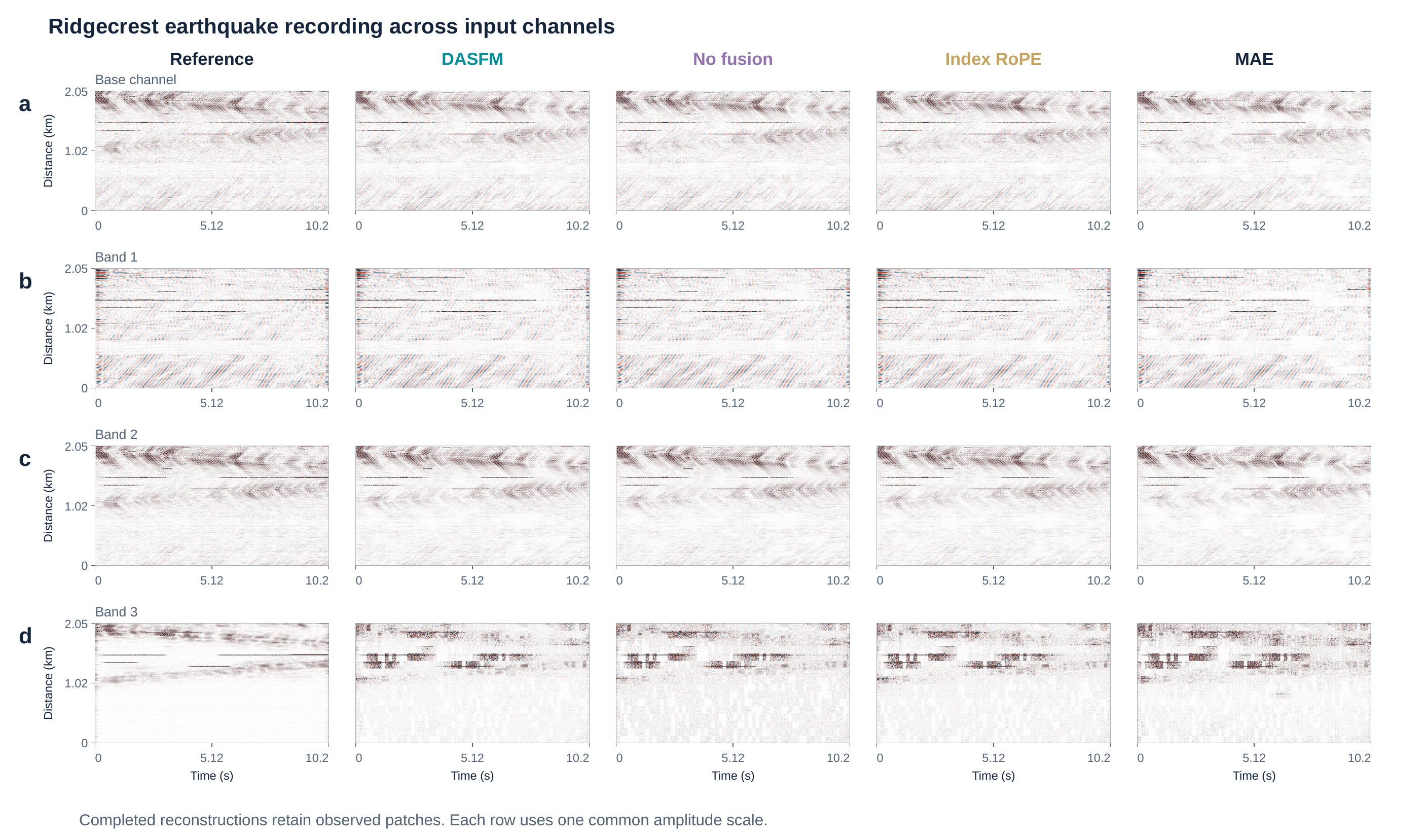}
  \caption{Reconstruction of a Ridgecrest earthquake recording across four input views. Rows \textbf{a--d} show the normalized base view and three frequency-band views (Band 1--3) of the same recording. Columns show the reference, DASFM, the no-fusion variant, Index RoPE and MAE. Completed reconstructions combine observed values at visible patches with predictions at masked patches, so differences should be assessed in the reconstructed regions. Within each row, models share the amplitude limits derived from that row's reference. The panels illustrate reconstruction on pretraining sources.}
  \label{fig:s2}
\end{figure}

\begin{figure}[!htbp]
  \centering
  \includegraphics[width=\linewidth]{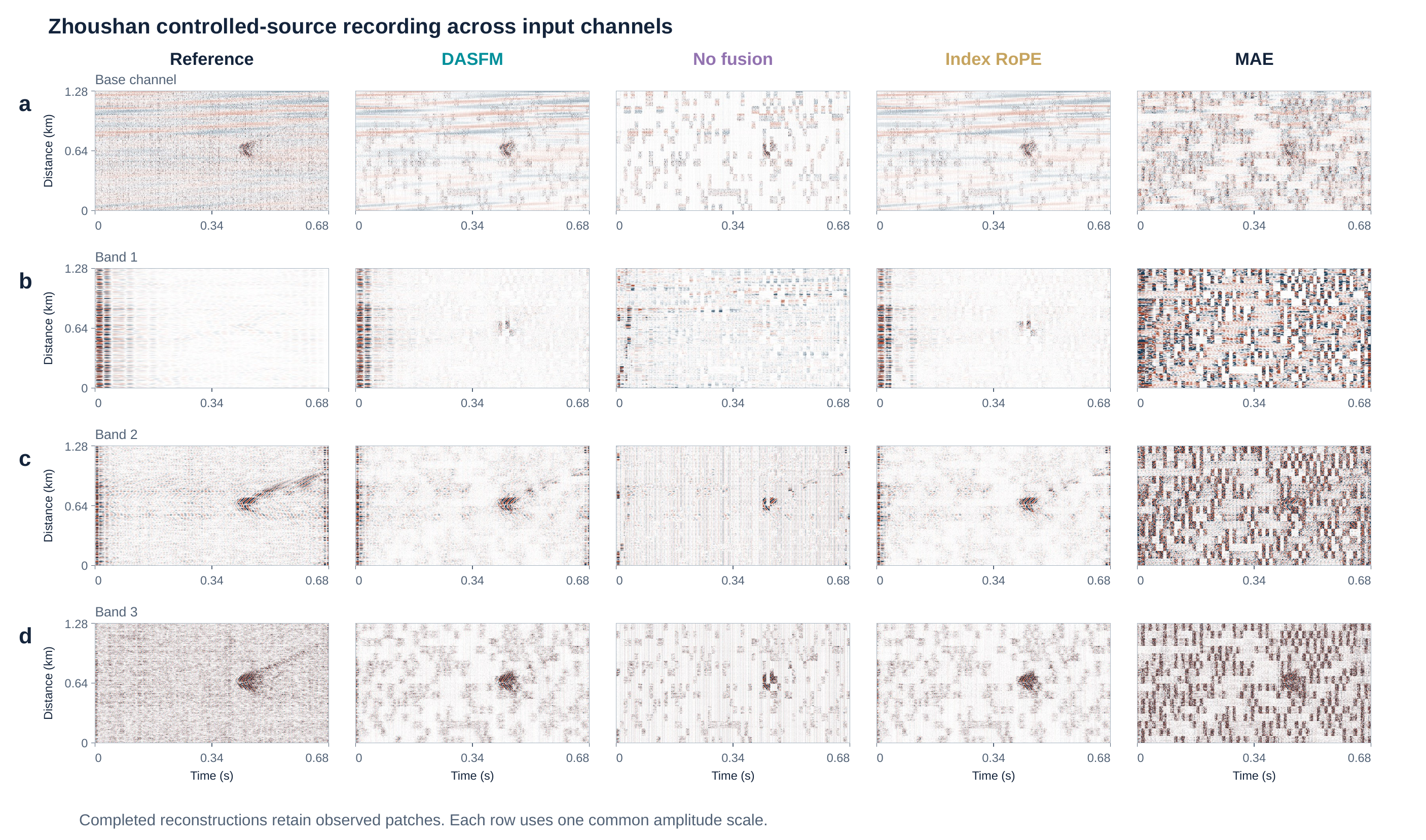}
  \caption{Reconstruction of a Zhoushan controlled-source recording across four input views. Rows \textbf{a--d} show the normalized base view and three frequency-band views (Band 1--3) of the same recording. Columns show the reference, DASFM, the no-fusion variant, Index RoPE and MAE. Completed reconstructions combine observed values at visible patches with predictions at masked patches, so differences should be assessed in the reconstructed regions. Within each row, models share the amplitude limits derived from that row's reference. The panels illustrate reconstruction on pretraining sources.}
  \label{fig:s3}
\end{figure}

\begin{figure}[!htbp]
  \centering
  \includegraphics[width=\linewidth]{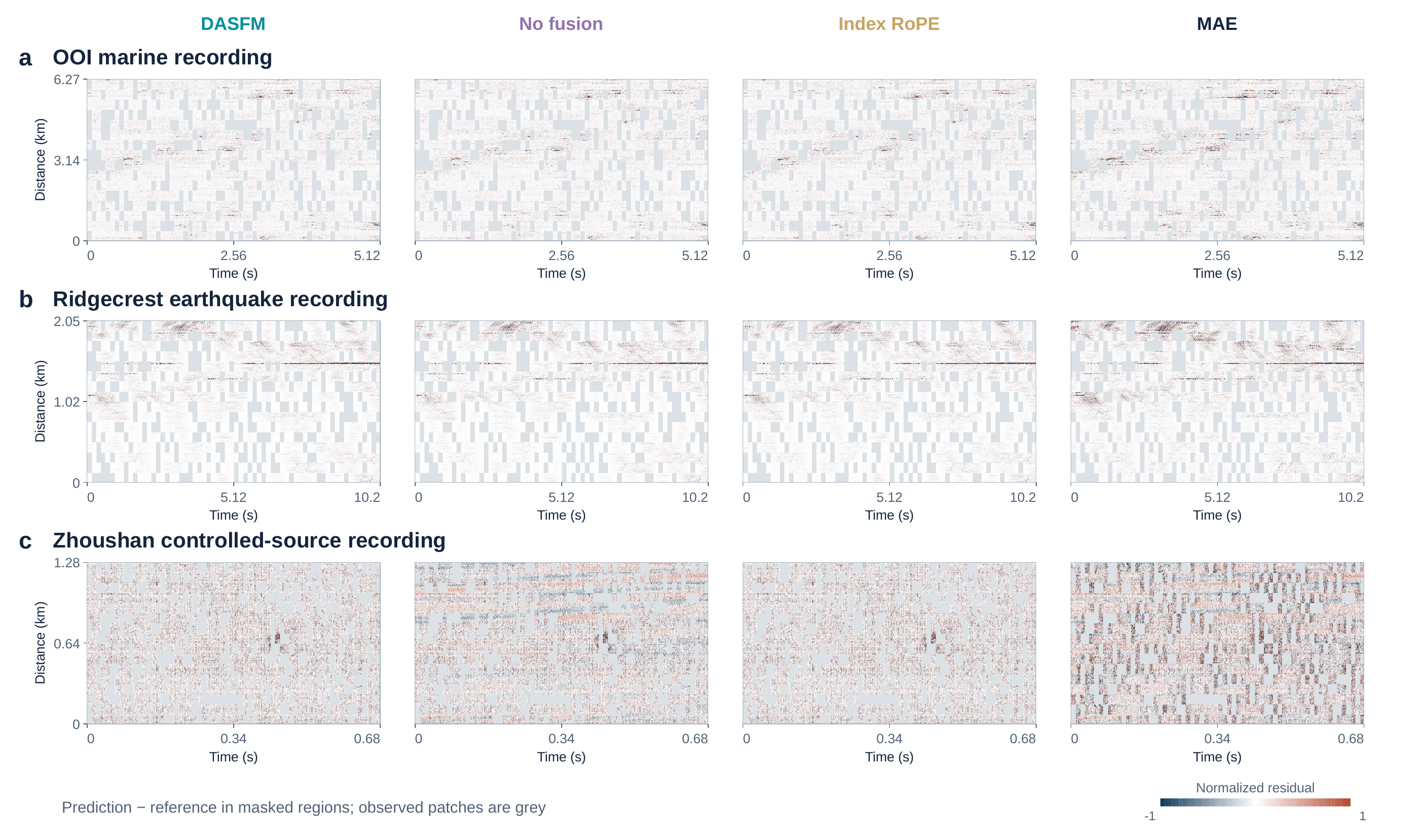}
  \caption{Masked-region reconstruction residuals for additional pretraining examples. Rows \textbf{a--c} show the base views of OOI marine, Ridgecrest earthquake and Zhoushan controlled-source records; columns compare DASFM, No fusion, Index RoPE and MAE. The OOI and Ridgecrest examples differ from Fig.~\ref{fig:pretraining}. Residuals are prediction minus reference in masked regions. Grey patches are visible observations excluded from this display, not regions of zero error. All panels share the same normalized residual limits. Values closer to zero indicate better amplitude agreement, while coherent residual structure indicates components not recovered.}
  \label{fig:s12}
\end{figure}

\section*{S2. Encoder implementation and task adaptation}
\phantomsection\makeatletter\def\@currentlabel{S2}\label{supp:architecture}\makeatother

DASFM uses four input views and non-overlapping $16\times16$ patches. The encoder contains 12 blocks with a feature dimension of 512, eight heads in each axial attention operation and a feed-forward hidden dimension of 2048. Cross-axis interaction uses 128-dimensional summaries and four attention heads. Its scalar gate is initialized to 0.1. The temporal rotary periods span 0.01--30~s, and the spatial periods span 1--10,000~m.

Masked patches are replaced by a learned mask token, and the full time--distance token grid passes through the encoder. A final layer normalization and linear projection map each output token to the values of its corresponding four-view patch, after which the patches are assembled into the reconstructed record. Thus, the pretraining reconstruction head is a linear prediction layer rather than a separate Transformer decoder.

Each input view is normalized using a robust amplitude scale before patch projection. During pretraining and downstream adaptation, polarity reversal, spatial reversal, gain perturbation, weak additive noise, and sparse channel corruption are used where they preserve the task label. Spatial reversal changes propagation direction but retains the identity of the spatial axis; the temporal and spatial axes are not exchanged.

Rotary encoding applies $\widetilde q_{a,i}=R_a(c_{a,i})q_{a,i}$ and $\widetilde k_{a,i}=R_a(c_{a,i})k_{a,i}$, with $c_{t,i}=t_i$ and $c_{x,j}=x_j$. The axis-specific block-diagonal rotations satisfy $R_a(c_i)^\top R_a(c_j)=R_a(c_j-c_i)$, yielding the relative-coordinate expression in equation~\ref{eq:physical_rope}.

Each axial attention operation is preceded by its own layer normalization and followed by a residual addition, with spatial attention applied before temporal attention. The coupling module normalizes the resulting grid $U_t^{(l)}$, averages it over space or time, and applies separate linear projections to obtain the temporal and spatial summaries. After summary normalization, the two cross-attention directions share a multihead-attention module. Each summary receives its attention update through a residual addition. Separate output projections restore the feature dimension, and broadcasting along the complementary axes maps both summaries back to the grid. Their sum is scaled by a learned scalar sigmoid gate and added to $U_t^{(l)}$.

Eight learned register tokens \cite{darcet2024registers} provide auxiliary memory for cross-axis interaction. Their projected states are appended to the memory for each cross-attention direction. Register queries also attend to the temporal, spatial, and register states. Their projected update is gated and added to the registers, and its mean is broadcast as an additional gated update to the grid. The resulting fused grid is denoted by $\widetilde Z^{(l)}$. A final pre-normalized feed-forward residual gives the block output,
\begin{equation}
Z^{(l+1)}=\widetilde Z^{(l)}+\operatorname{FFN}(\operatorname{LN}(\widetilde Z^{(l)})).
\end{equation}

Event localization uses a dense detection head that predicts an event heatmap, box offsets and localization quality. Whale-call segmentation uses a progressive decoder to recover a dense time--distance probability map. Denoising uses a waveform decoder, and event classification pools the encoded representation before binary prediction. Encoder-based representation comparisons use identical task heads. For full-encoder adaptation, the backbone learning rate is smaller than that of the task head.

Freezing the encoder evaluates features available to a newly trained predictor, whereas fine-tuning also adjusts the features to the downstream objective.

The masked autoencoder, pretrained on the same records but treating them as generic images, and the task-specific convolutional networks provide alternative model baselines. The no-fusion and Index RoPE variants assess the corresponding DASFM components. MAE and both variants were pretrained on the same corpus with the same procedure as DASFM until the reconstruction loss stabilized.

\section*{S3. Zhoushan acquisition settings and localization}
\phantomsection\makeatletter\def\@currentlabel{S3}\label{supp:zhoushan}\makeatother

The marine active-source experiment used a vessel-borne electrical sparker and an existing submarine telecommunications cable. Table~\ref{tab:acquisition_metadata} distinguishes gauge length (GL), the measurement interval along the fiber, from channel spacing ($\Delta x$), the separation between output channels. Instruments A and B are identifiers used here to distinguish the two instruments, not manufacturer names. Conditions are named by what changes relative to the training condition. Source, the largest acquisition group, provided the training data for the transfer experiment, with 953 training and 167 validation samples. All samples from each of the other conditions were used for cross-acquisition evaluation. Spacing, Gauge and Gauge + spacing changed channel spacing, gauge length, or both within instrument A; Instrument used instrument B with additional acquisition changes and was recorded on the following day. No target-acquisition retraining was performed. For full-data training, samples from all five conditions were pooled before the held-out split.

\begin{table}[!htbp]
\caption{Acquisition conditions and sample counts in the Zhoushan marine active-source experiment. GL denotes gauge length, $\Delta x$ channel spacing, and $f_s$ sampling rate. Sample counts include the additionally reviewed data used in the experiments. Source is the training acquisition for the transfer experiments. Spacing, Gauge and Gauge + spacing change channel spacing, gauge length and both, respectively. Instrument uses instrument B and differs in all three acquisition settings, whereas the other conditions use instrument A.}
\label{tab:acquisition_metadata}
\centering\small
\begin{tabular*}{\linewidth}{@{\extracolsep{\fill}}llrrrrrr@{}}
\toprule
Condition & Instrument & GL (m) & $\Delta x$ (m) & $f_s$ (Hz) & Event & Non-event & Total \\
\midrule
Source & A & 16 & 2 & 1500 & 402 & 718 & 1,120 \\
Spacing & A & 16 & 5 & 1500 & 261 & 424 & 685 \\
Gauge & A & 8 & 2 & 1500 & 202 & 517 & 719 \\
Gauge + spacing & A & 10 & 5 & 1500 & 79 & 237 & 316 \\
Instrument & B & 10 & 5 & 1550 & 220 & 517 & 737 \\
\bottomrule
\end{tabular*}
\end{table}

DASFM denotes the complete physical-coordinate model. No fusion removes cross-axis fusion, whereas Index RoPE uses ordinary index-based rotary positional encoding. MAE is the masked-autoencoder baseline pretrained on the same records but treating them as generic images, and Scratch is DASFM without pretraining. F1@30 and F1@50 are reported as percentages; mean box IoU is on a 0--1 scale. Results are reported for each target separately, without cross-target averaging.

\begin{table}[!htbp]
\caption{Localization with the complete labeled training set, comparing baseline models and DASFM components. F1@30 and F1@50 use box intersection-over-union (IoU) thresholds of 0.30 and 0.50, respectively, and are reported in percent. Under the stricter F1@50 criterion, which requires closer agreement with the annotated signal extent, DASFM leads No fusion by 2.45 points and Index RoPE by 2.30 points.}
\label{tab:zhoushan_full}
\centering\small
\begin{tabular}{llrrr}
\toprule
Setting & Model & F1@30 & F1@50 & Mean box IoU \\
\midrule
Full data & DASFM & \textbf{97.51} & \textbf{95.24} & \textbf{0.7439} \\
Full data & MAE & 95.24 & 90.11 & 0.7082 \\
Full data & Scratch & 96.31 & 91.24 & 0.7147 \\
Full data & Faster R-CNN & 97.25 & 92.56 & 0.7358 \\
\midrule
Ablation & No fusion & \textbf{97.75} & 92.79 & \textbf{0.7481} \\
Ablation & DASFM & 97.51 & \textbf{95.24} & 0.7439 \\
Ablation & Index RoPE & 96.16 & 92.94 & 0.7213 \\
\bottomrule
\end{tabular}
\end{table}

With 10\% of labels, head-only adaptation freezes the encoder and trains the detection head. Last2 updates only the final two encoder blocks and the head. The ImageNet-initialized Faster R-CNN comparison uses full fine-tuning and is included as an engineering reference under a different adaptation regime, not a matched ranking against the restricted Transformer configurations.

\begin{table}[!htbp]
\caption{Localization with 10\% of labels. Head-only trains the detection head with the encoder frozen; Last2 also updates the final two encoder blocks. DASFM outperforms MAE under both regimes, with the larger F1@50 gain under a frozen encoder indicating that useful localization features are already available before backbone adaptation. ImageNet-initialized Faster R-CNN uses full fine-tuning, unlike the restricted adaptation of the Transformer models. F1 scores are percentages.}
\label{tab:zhoushan_low_labels}
\centering\small
\begin{tabular}{llrrr}
\toprule
Adaptation & Model & F1@30 & F1@50 & Mean box IoU \\
\midrule
Head-only & DASFM & \textbf{90.38} & \textbf{77.76} & \textbf{0.6080} \\
Head-only & MAE & 83.48 & 66.69 & 0.5579 \\
\midrule
Last2 & DASFM & \textbf{90.10} & \textbf{77.92} & \textbf{0.6075} \\
Last2 & MAE & 88.22 & 73.29 & 0.5911 \\
\midrule
Full fine-tuning & Faster R-CNN (ImageNet) & 93.07 & 85.38 & 0.6747 \\
\bottomrule
\end{tabular}
\end{table}

\begin{table}[!htbp]
\caption{Generalization across acquisition settings within instrument A, with training on Source and direct application to Spacing, Gauge and Gauge + spacing (Table~\ref{tab:acquisition_metadata}). Under the stricter F1@50 criterion, DASFM leads No fusion by 6.30 points on Spacing, and on Gauge + spacing it leads at both thresholds. F1 scores are percentages.}
\label{tab:zhoushan_transfer}
\centering\small
\begin{tabular}{llrrr}
\toprule
Target & Model & F1@30 & F1@50 & Mean box IoU \\
\midrule
Spacing & DASFM & 90.95 & \textbf{77.67} & \textbf{0.5832} \\
Spacing & No fusion & \textbf{91.53} & 71.37 & 0.5659 \\
Spacing & Index RoPE & 89.02 & 72.26 & 0.5513 \\
Spacing & MAE & 87.98 & 63.14 & 0.4971 \\
Spacing & Faster R-CNN & 83.61 & 60.66 & 0.4764 \\
\midrule
Gauge & DASFM & \textbf{98.28} & \textbf{93.86} & \textbf{0.7613} \\
Gauge & No fusion & 95.76 & 91.27 & 0.7392 \\
Gauge & Index RoPE & 96.10 & 91.84 & 0.7448 \\
Gauge & MAE & 92.70 & 88.42 & 0.7090 \\
Gauge & Faster R-CNN & 91.67 & 87.75 & 0.7269 \\
\midrule
Gauge + spacing & DASFM & \textbf{88.73} & \textbf{76.26} & \textbf{0.5642} \\
Gauge + spacing & No fusion & 62.61 & 52.17 & 0.4300 \\
Gauge + spacing & Index RoPE & 86.52 & 75.18 & 0.5044 \\
Gauge + spacing & MAE & 52.73 & 36.36 & 0.3282 \\
Gauge + spacing & Faster R-CNN & 73.68 & 44.59 & 0.4223 \\
\bottomrule
\end{tabular}
\end{table}

\begin{table}[!htbp]
\caption{Generalization from Source to Instrument without target-specific retraining. Instrument, gauge length, channel spacing and sampling rate change together (Table~\ref{tab:acquisition_metadata}). DASFM improves both detection-overlap scores and mean box IoU relative to the comparison models. The reductions after removing fusion or replacing physical coordinates indicate that both components contribute under these combined acquisition changes. F1 scores are percentages.}
\label{tab:zhoushan_instrument}
\centering\small
\begin{tabular}{lrrr}
\toprule
Model & F1@30 & F1@50 & Mean box IoU \\
\midrule
DASFM & \textbf{86.49} & \textbf{59.46} & \textbf{0.5172} \\
No fusion & 57.94 & 37.38 & 0.3746 \\
Index RoPE & 69.40 & 38.25 & 0.3974 \\
MAE & 33.68 & 12.83 & 0.2727 \\
Faster R-CNN & 61.02 & 36.02 & 0.4112 \\
\bottomrule
\end{tabular}
\end{table}

\section*{S4. Continuous whale-call segmentation}
\phantomsection\makeatletter\def\@currentlabel{S4}\label{supp:whale}\makeatother

Trajectory-point recall is the fraction of valid raster points on manually annotated trajectory center lines for which predicted foreground occurs within a neighbourhood of $\pm0.08$~s and $\pm3$ sensing channels. Pixel F1 measures agreement with the annotated time--distance support. Tolerant pixel F1 allows small offsets from the manual traces to distinguish positional deviations from missed structure. DASFM's improvement over the baselines was present under both strict and tolerant pixel matching.

Training and test data were split by file (about one minute each) before windowing, so no window is shared between them. Trajectories were traced in a seismic color display, and segments obscured by noise were connected along the visible moveout. Evaluation used 21,840 windows of $1024\times256$ temporal samples and channels, with strides of 256 samples and 64 channels, giving 75\% overlap along both axes. Overlapping probabilities were merged before comparison with manually rasterized trajectory annotations. Tolerant scoring allowed deviations of $\pm16$ temporal samples and $\pm3$ channels. Strict pixel F1 was 0.6473 for DASFM, 0.6140 for U-Net and 0.5887 for MAE. The pixel-level precision--recall area was 0.6651 for DASFM, 0.6211 for U-Net and 0.5947 for the masked-autoencoder baseline.

\begin{figure}[!htbp]
  \centering
  \includegraphics[width=\linewidth]{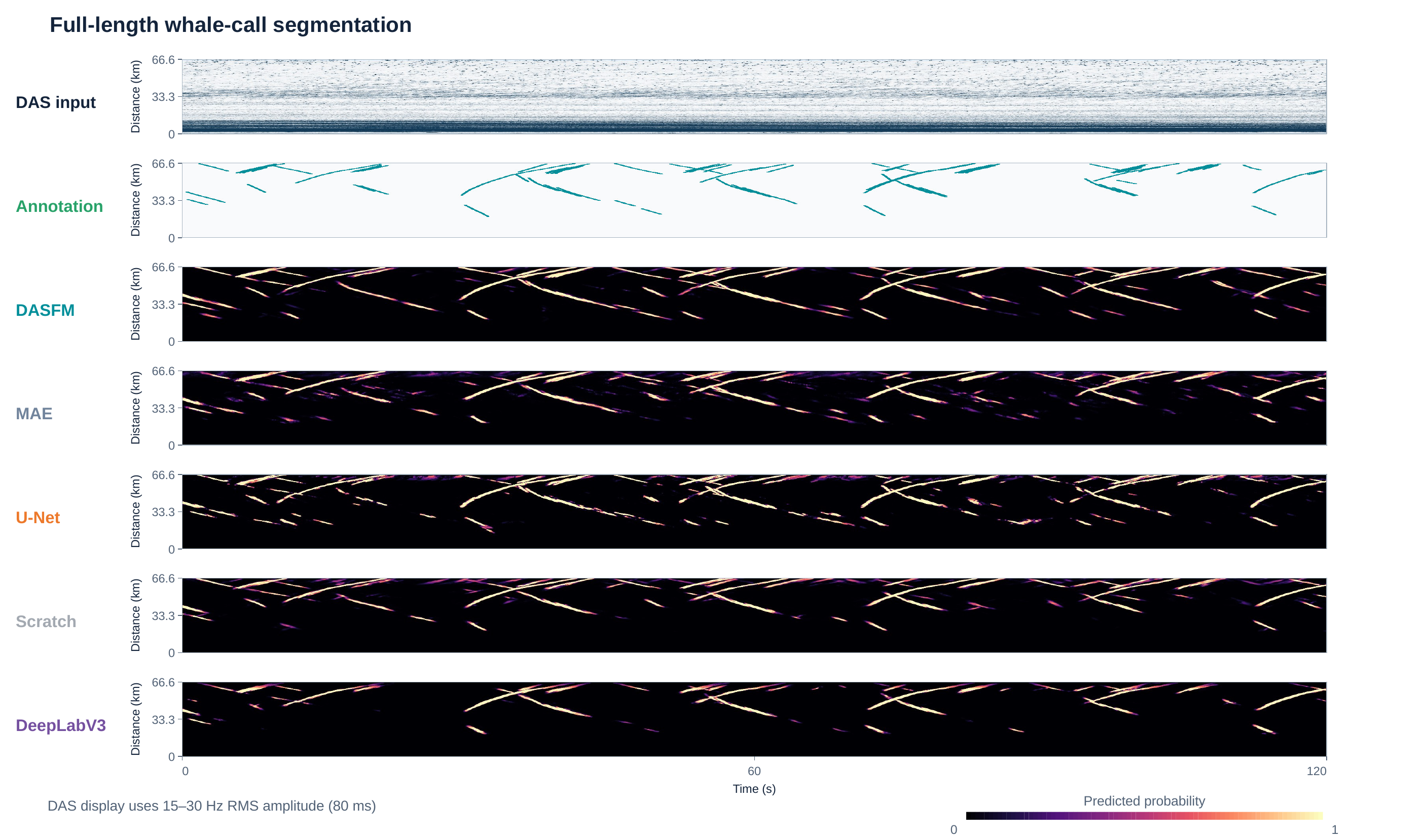}
  \caption{Whale-call segmentation over the full two-minute recording containing the intervals in Fig.~\ref{fig:whale}. Rows show the DAS input, rasterized manual annotation, and predictions from DASFM, MAE, U-Net, Scratch and DeepLabV3. Scratch uses a randomly initialized DASFM encoder. The input displays root-mean-square (RMS) amplitude over 80~ms windows after 15--30~Hz filtering, rather than signed instantaneous amplitude. All prediction maps share a probability scale from 0 to 1. Annotation and probability maps are reduced by pixelwise maxima for display only.}
  \label{fig:s7}
\end{figure}

\section*{S5. Microseismic classification}
\phantomsection\makeatletter\def\@currentlabel{S5}\label{supp:classification}\makeatother

For FORGE classification, the leftmost 200 channels containing persistent acquisition artifacts are removed, and the remaining complete window is resized rather than cropped around a presumed event location, with the sampling interval and channel spacing rescaled accordingly. Operating thresholds are selected by F1 on the 2022 validation set and then held fixed for evaluation on the manually checked 2019 data.

The FORGE 2022 dataset contained 1,151 training, 240 validation and 229 test examples, with 10 adaptation epochs for the primary comparison. The F1 results are reported in Table~\ref{tab:main_results}. Performance on the 2022 test set saturated quickly for the strongest models, so the cross-year evaluation on 2019 provides the discriminating comparison. On the 2022 test set, DASFM missed three events and produced no false positives; ResNet-50 also missed three events and produced two false positives.

On the 2019 records, DASFM retained specificity 1.0000 and missed 23 events. ResNet-50 had event recall 0.7372 and specificity 0.8438. The cross-year comparison therefore involves both event recovery and rejection of background noise, complementing the aggregate F1 results.

\section*{S6. Denoising evaluation and visual comparisons}
\phantomsection\makeatletter\def\@currentlabel{S6}\label{supp:denoising}\makeatother

All models were evaluated on the same 75 realizations combining synthetic clean seismic signals with recorded FORGE noise. Raw-domain evaluation was complemented by shared AGC and phase-centered evaluation. Shared gain factors retain comparability between predictions and targets. 

We construct a stabilized shared gain from the local root mean square of the clean reference and apply it to both the reference and prediction. This gain is used for AGC-domain evaluation and an auxiliary mean-squared-error loss, giving weak-amplitude structures greater weight without independently normalizing away amplitude errors. The gain is held fixed during gradient computation, and the network predicts amplitudes in the original domain.

Window-level comparisons in Table~\ref{tab:main_results} show higher raw and AGC SNR gains for DASFM than for all three baselines. Its raw-domain mean squared error was $5.37\times10^{-4}$. Restricting evaluation to phase-centered regions also retained the benefit over random initialization, with raw and AGC gains of 8.360 and 17.480~dB, compared with 7.585 and 16.912~dB for Scratch. The recovery advantage therefore extends to the selected arrival regions rather than depending solely on the remainder of the record.

Complete-record inference uses $1600\times721$ arrays with reflective padding and no tiled prediction. DASFM achieved raw and AGC SNR gains of 9.606 and 24.036~dB, compared with 8.358 and 23.458~dB for Scratch. Across the 75 realizations, DASFM improved the raw gain in 72 and the AGC gain in 71, with both improving in 68. The aggregate advantage is thus accompanied by gains across most individual records.

\begin{figure}[!htbp]
  \centering
  \includegraphics[width=\linewidth]{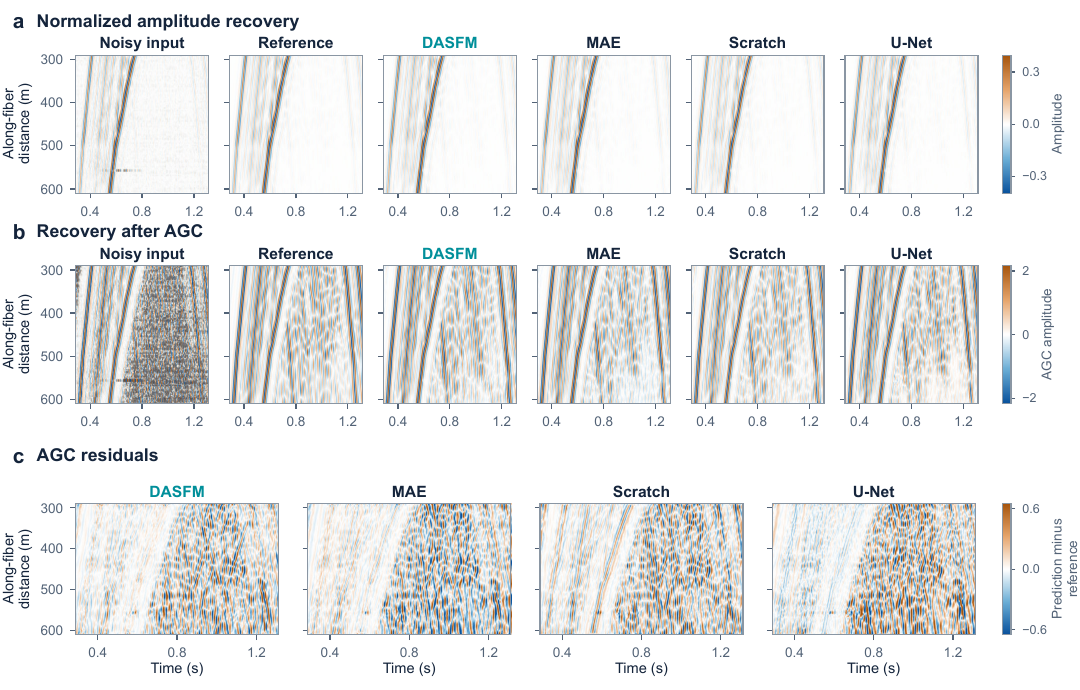}
  \caption{Amplitude recovery and residuals for the Marmousi2 example and window in Fig.~\ref{fig:denoising}. \textbf{a}, Normalized signed amplitudes of the noisy input, clean synthetic reference and outputs from DASFM, MAE, Scratch and U-Net. \textbf{b}, The same signals after automatic gain control (AGC), using a common divisor derived from the clean reference to make weaker portions more visible. \textbf{c}, Prediction-minus-reference residuals after the same gain; values closer to zero indicate closer amplitude recovery. Scratch is randomly initialized DASFM. Each row uses common symmetric color limits without model-specific rescaling. Time and along-fiber distance are referenced to the complete record, with distance increasing downward from the shallow end of the fiber.}
  \label{fig:s8}
\end{figure}

\begin{figure}[!htbp]
  \centering
  \includegraphics[width=\linewidth]{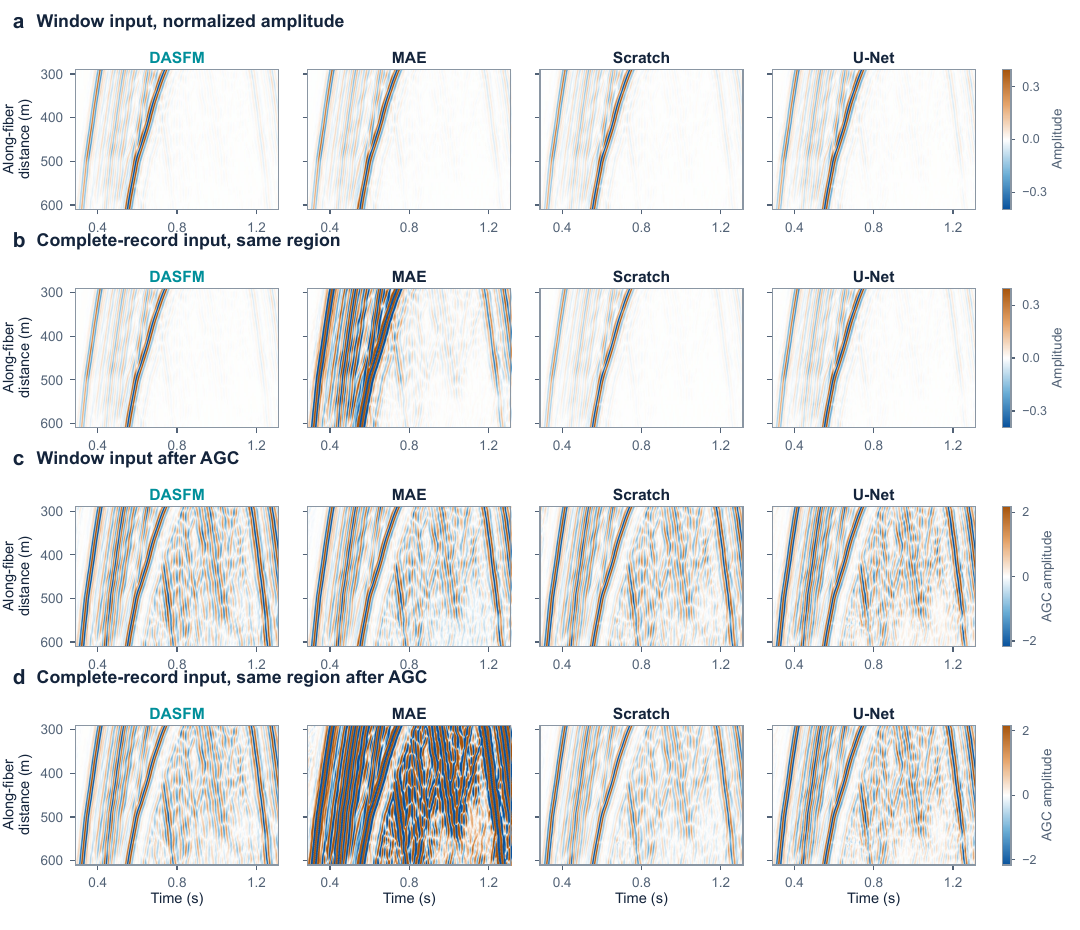}
  \caption{Effect of input extent on denoising the same region of the event in Fig.~\ref{fig:denoising}. Columns show DASFM, MAE, Scratch and U-Net. Each model receives either a $1024\times256$ window or the complete $1600\times721$ record, with dimensions ordered as time samples $\times$ sensing channels. \textbf{a,b}, Normalized-amplitude predictions for window and complete-record input. \textbf{c,d}, The corresponding predictions after shared reference-derived AGC. Complete-record predictions are cropped to the window region, so each panel depicts the same physical interval. Noisy values, targets and gains within that interval are identical between input settings. Paired rows share symmetric limits without model-specific rescaling. Common inputs and references appear in Fig.~\ref{fig:s8}.}
  \label{fig:s9}
\end{figure}

The visual comparisons use synthetic clean targets and a shared amplitude scale. Figure~\ref{fig:denoising} and Figs.~\ref{fig:s8} and~\ref{fig:s9} use case039 (event\_000437), simulated in region 07 of Marmousi2. The velocity image shows the native regional model rather than the smoothed solver grid. The vertical sensing fiber spans 900~m. At a temporal interval of 1~ms and channel spacing of 1.25~m, the full input contains $1600\times721$ samples. The selected $1024\times256$ window covers time indices $[288,1312)$ and channel indices $[232,488)$, corresponding to 0.288--1.312~s and an along-fiber interval starting at 290~m. The detail in Fig.~\ref{fig:denoising}c covers 0.760--1.100~s and 350--500~m.

For the paired input-size comparison, the window and complete-record predictions use identical noisy values and clean targets within the displayed region. Filtering and normalization precede cropping, without separate window renormalization or noise regeneration. The AGC divisor is derived from the complete clean reference and cropped consistently for both views. All four models are shown with common symmetric limits, without model-specific rescaling. The full-record predictions are cropped to the same region for display.

\section*{S7. Computational cost and inference memory}
\phantomsection\makeatletter\def\@currentlabel{S7}\label{supp:compute}\makeatother

We compared inference through a single DASFM encoder block and a single full-attention MAE encoder block on an NVIDIA A100 with batch size 8 and BF16 precision. The blocks contain 4.668 million and 3.152 million parameters, respectively. Table~\ref{tab:resource_cost} reports GFLOPs and peak inference GPU memory for three input sizes, with memory measured both without and with SDPA enabled.

\begin{table}[!htbp]
\caption{Single-block inference resources on an NVIDIA A100 with batch size 8 and BF16 precision. Input dimensions are time samples $\times$ channels. DASFM and MAE contain 4.668 M and 3.152 M parameters per block. Memory is reported without and with scaled dot-product attention (SDPA).}
\label{tab:resource_cost}
\centering\small
\begin{tabular*}{\linewidth}{@{\extracolsep{\fill}}llrrr@{}}
\toprule
Input size & Model & GFLOPs $\downarrow$ & \multicolumn{2}{c}{Peak GPU memory (MiB) $\downarrow$} \\
\cmidrule(l){4-5}
 & & & Without SDPA & With SDPA \\
\midrule
$1024\times256$ & DASFM & 70.40 & \textbf{159.37} & 159.37 \\
 & MAE & \textbf{68.80} & 726.46 & \textbf{141.27} \\
\midrule
$2048\times512$ & DASFM & \textbf{286.28} & \textbf{715.69} & 555.69 \\
 & MAE & 481.22 & 10523.21 & \textbf{501.27} \\
\midrule
$2048\times1024$ & DASFM & \textbf{576.34} & \textbf{1403.81} & 1083.81 \\
 & MAE & 1512.15 & 41503.21 & \textbf{981.27} \\
\bottomrule
\end{tabular*}
\end{table}

Relative to MAE, DASFM increases the parameter count by 48.1\%. Its FLOPs are 2.3\% higher at $1024\times256$, but 40.5\% and 61.9\% lower at $2048\times512$ and $2048\times1024$, respectively. Without SDPA, peak memory is substantially lower for DASFM at all three sizes. With SDPA enabled, the two models have comparable peak memory (Table~\ref{tab:resource_cost}), and the reduction in operation count at larger inputs remains.

\begin{figure}[!htbp]
  \centering
  \includegraphics[width=\linewidth]{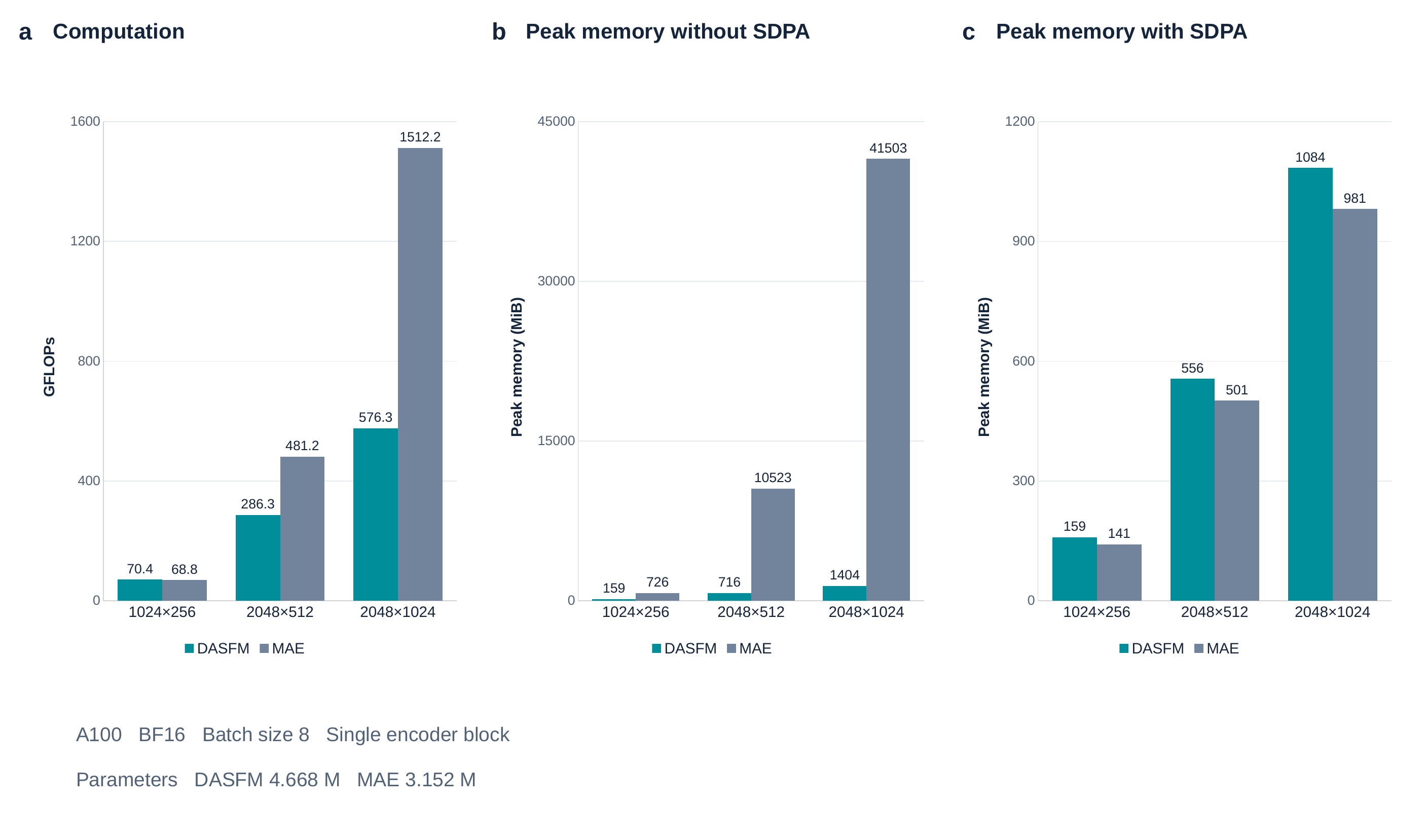}
  \caption{Input-size dependence of single-block inference resources. \textbf{a}, Floating-point operation count in GFLOPs. \textbf{b,c}, Measured peak GPU memory without and with scaled dot-product attention (SDPA), respectively. Bars compare DASFM with full-attention MAE at the three time-sample $\times$ channel input sizes shown on the horizontal axes. All measurements use an NVIDIA A100, BF16 precision and batch size 8. Memory panels have different vertical scales and should be compared using their numerical axes. The figure visualizes Table~\ref{tab:resource_cost}.}
  \label{fig:s11}
\end{figure}

\end{document}